\documentclass[11pt,a4paper]{article}
\usepackage[margin=2.4cm]{geometry}
\usepackage[T1]{fontenc}
\usepackage{mathptmx}
\usepackage{amsmath,amssymb}
\usepackage{graphicx}
\usepackage{booktabs}
\usepackage{array}
\usepackage[font=small,labelfont=bf]{caption}
\usepackage[round,authoryear]{natbib}
\usepackage{xcolor}
\usepackage[colorlinks=true,linkcolor=blue!50!black,citecolor=blue!50!black,urlcolor=blue!50!black]{hyperref}
\usepackage{microtype}
\usepackage{placeins}

\newcommand{\tstar}{t^{*}}
\newcommand{\wmax}{w_{\max}}
\newcommand{\wout}{w_{\mathrm{out}}}

\title{How the shape of the STDP window lets one neuron\\learn repeating spike patterns}
\author{Mohammad Danesh$^{2}$ and Alireza Valizadeh$^{1,2,*}$\\[4pt]
\small $^{1}$Zapata-Brice\~no Institute of Neuroscience, Madrid, Spain\\
\small $^{2}$Institute for Advanced Studies in Basic Sciences (IASBS), Zanjan, Iran\\[2pt]
\small $^{*}$Corresponding author: valizadeh@gmail.com}
\date{\small Preprint, 2 December 2026}

\begin{document}
\maketitle

\begin{abstract}
A leaky integrate-and-fire neuron with spike-timing-dependent plasticity (STDP) becomes a detector of a
spike pattern that repeats at random times in equally dense Poisson activity, and its response latency
moves to the beginning of the pattern. Earlier work established this by simulation and found the detector's
operating point by search. Here we derive it. (i)~A trained detector integrates a stretch
$\tstar=\tau_m\ln[\rho/(\rho-1)]$ of the pattern and fires at latency $\tstar$, where $\rho$ is the
pattern's drive relative to threshold; the formula matches parameter sweeps to a median of 8\% and
reproduces the window that an exhaustive threshold search found before. (ii)~The latency drifts to the
onset because the STDP window potentiates inputs over a growth zone $G$ longer than $\tstar$. A window whose
potentiation turns into depression beyond a crossing of a few milliseconds, as measured in hippocampal
slices, sets $G$ of order $\tstar$. The slack $G-\tstar$ then decides both whether the neuron learns, with
one curve for patterns of different density, and how far its latency still creeps: at a slack of about one
millisecond the neuron learns in most trials and its latency moves by one to two and a half milliseconds
in 800 s,
where the classical window brings it to the onset within 100 s. (iii)~STDP prunes a detector to the
minimal set of inputs that reaches threshold, and we derive the margin it keeps, $z\,\sigma_s/\tstar$.
Post-before-pre depression lowers $z$ five-fold: a detector trained with it fails when one input spike is
missing, and synaptic background noise after learning erodes it further. Without that depression a
detector that fires more than once per presentation keeps spare inputs and tolerates a missing spike; for a
detector that fires once, background noise adds spare inputs as the formula predicts but too few to make
it robust. A short potentiating lobe on the post-before-pre side, about a millisecond wide, keeps the
inputs that arrive just after the spike: the neuron then tolerates one and two missing input spikes,
learns as often, creeps no more and stays silent on unseen input, at the cost of a second spike per
presentation in about a quarter of neurons. (iv)~Facing many patterns of unequal frequency, a detector can keep a pattern only if that
pattern takes more than $|\wout|/A_+$ of its spikes, the ratio of the fixed depression to the peak
potentiation. Without a fixed depression this floor vanishes, the neuron keeps nearly every pattern and
fires on any input. With it, neurons are selective and silent on unseen input, and rare patterns are
seldom adopted, but the boundary between adopted and ignored patterns is set during acquisition and does
not move with $\wout$ as the floor alone predicts. For equally frequent patterns the same rule sets a
capacity: a neuron holds at most about $W(\tstar)/|\wout|$ patterns, whatever the number presented. The
measured capacity follows this scaling at half its value, up to eight patterns per neuron with no false
alarms, without the per-$P$ tuning of threshold and time constant used in earlier work.
\end{abstract}

\section*{Author summary}
Neurons in sensory areas see the same spatiotemporal pattern of spikes again and again whenever the same
stimulus returns. A classic model shows that a single neuron with a Hebbian learning rule sensitive to
spike timing can discover such a pattern by itself, with no teacher, and respond to its beginning. That
model was studied by simulation, and its parameters were tuned by trial and error. We asked what the rule
actually converges to, and found that four of its properties can be written down in closed form. The
first is how long a stretch of the pattern the neuron ends up reading. The second is why its response
creeps towards the start of the pattern: a learning window whose potentiation turns into depression after
a few milliseconds slows the creep to about a millisecond in a quarter of an hour, but only at a price,
because the same setting that lets the neuron learn reliably also lets it creep. The third is how much
safety margin the neuron keeps above its firing threshold: very little, so that one missing input spike
silences it, unless it fires more than once each time the pattern appears or its synapses also strengthen
slightly when an input arrives just after the neuron has fired, which keeps a few spare inputs in
reserve. The fourth is which of many
patterns of unequal frequency a neuron can keep, and why it needs a fixed depression at every spike to stay
selective. Each formula was then tested in simulation, and one of them recovers a result that had
previously required an exhaustive search. The formulas say which features of the rule matter and in which
direction, so that a detector can be designed rather than tuned. They also make a prediction about real
synapses: the lag at which potentiation turns into depression sets the length of pattern a neuron can
read.

\section{Introduction}

Repeating spatiotemporal spike patterns, precise to a millisecond and lasting tens to hundreds of
milliseconds, are reported in many preparations, and different stimuli evoke different patterns
\citep{Abeles1991,Prut1998,Ikegaya2004,Luczak2015}. Cortical neurons can fire with millisecond precision
when their input is repeated \citep{Mainen1995}, and the first spikes after a stimulus already carry much of
its identity \citep{Thorpe2001,GollischMeister2008}. Humans learn to recognise a sample of noise heard a few
times, so a repeated pattern without any other structure is enough to form a memory
\citep{Agus2010}. Supervised rules can train a neuron to respond to chosen patterns
\citep{GutigSompolinsky2006,PonulakKasinski2010,Florian2012}. How a
downstream neuron can extract such a pattern without supervision was answered for one neuron by
\citet{Masquelier2008}: a leaky integrate-and-fire (LIF) neuron receiving many afferents through synapses
with spike-timing-dependent plasticity (STDP)
\citep{Gerstner1996,Markram1997,BiPoo1998,AbbottNelson2000,CaporaleDan2008,Feldman2012} becomes selective to a pattern hidden
in equally dense Poisson activity, and its response latency moves to the beginning of the pattern, as STDP
makes neurons tune to their earliest inputs \citep{Song2000,Guyonneau2005}. The mechanism works for
rate-modulated input as well \citep{Gilson2011}, and \citet{Masquelier2018} showed that the optimal
detector integrates only a short stretch of the pattern, and that STDP with a fixed depression at every
output spike reaches that optimum when the threshold is suitably chosen. The threshold was found by
exhaustive search, the latency reduction was described qualitatively, and the margin that the trained
detector keeps above threshold was not analysed. \citet{MasquelierKheradpisheh2018}
extended the single neuron to several patterns, in a localist or a distributed code. The same mechanism
underlies phase-of-firing codes under oscillations \citep{Masquelier2009b} and unsupervised spiking networks
for vision \citep{DiehlCook2015,Kheradpisheh2018}.

This paper derives what those simulations found. Four questions are answered in closed form and then
tested. To which window and latency does a detector converge? Why does the latency drift to the onset, and
can the shape of the STDP window stop it without competition between neurons? What margin above threshold
does STDP leave, and what sets it? And when several patterns of unequal frequency compete for one neuron,
which of them can it keep?

The central result is a plasticity profile designed from the theory. Its pre-before-post lobe turns from
potentiation into depression a few milliseconds after the coincidence, so that it potentiates only the
stretch of the pattern the neuron reads; it has no post-before-pre depression; and it adds a potentiating
lobe about a millisecond wide just after the postsynaptic spike. Each of the three features follows from a
derivation below, and each has an experimental counterpart: STDP windows measured across the brain differ
in sign, symmetry and width with cell type, synapse location and firing pattern, and none of the three
features is foreign to them.

The answers rest on one observation. After learning the synapses of additive STDP are bimodal
\citep{Song2000,vanRossum2000,Rubin2001,Gutig2003},
so a trained detector is a set of winners at the upper bound and the rest near zero, and its behaviour
follows from the density of winner spikes. Every simulation in this paper is of one neuron. To report
probabilities, such as the probability that a neuron learns, we repeat the simulation many times with
fresh initial weights, fresh background noise and, in groups, fresh patterns.

\paragraph{Contributions.}
The main contribution is a three-feature plasticity profile, derived from the theory and grounded in the
experimental diversity of STDP windows, that turns a fragile, drifting detector into a stable and robust
one: a three-phase pre-before-post window that slows the drift (ii), no post-before-pre depression and a
short post-before-pre potentiating lobe that give a margin (iv). In detail:
(i)~The window and latency $\tstar$ to which STDP drives a detector, validated on sweeps and on the
results of \citet{Masquelier2018}, which turns the threshold into a design parameter. (ii)~The growth zone
$G$ of the STDP window as the cause of latency drift, a three-phase window with $G$ of order $\tstar$ as a
remedy in a single neuron, where earlier work used competition \citep{Masquelier2009}, and the measured law
by which the slack $G-\tstar$ sets both the probability of learning and the residual drift. (iii)~The
running integral of the window, which says when a window shape with late depression fails. (iv)~A
derivation of the margin left by STDP, which explains why post-before-pre depression is harmful, tests
of what does and does not widen it, and a short post-before-pre potentiating lobe that gives the margin
without harming learning, drift or selectivity. (v)~The share rule and the frequency floor $|\wout|/A_+$ for a neuron
facing many patterns, which shows why a fixed depression per output spike is a requirement of the
multi-pattern problem, together with the finding that which patterns are adopted is decided during
acquisition, and the capacity $W(\tstar)/|\wout|$ for equally frequent patterns, measured up to 24 patterns.

\section{Results}

\subsection{Model and measures}
\label{sec:model}

$N$ afferents fire as independent Poisson processes at rate $r$. One stretch of this activity, of length
$L$, is generated once and kept, the frozen pattern. It is pasted into fresh Poisson activity at random
onsets, covering 25\% of the time with gaps of at least $L$; inside a presentation the afferents'
background spikes are removed, so the rate is the same inside and outside the pattern
\citep{Masquelier2008}. The pattern is invisible to any measure of rate; only the return of the same spike
times distinguishes it from the background. For the multi-pattern experiments, $P$ frozen patterns are
presented back to back with no gaps, in random order drawn from a Zipf distribution.

The neuron receives every afferent through one synapse, with no conduction delay. It is a LIF neuron with
delta synapses, threshold $\theta=1$, reset to 0 and a 2 ms refractory period. Its membrane time
constant $\tau_m$ is fixed where stated and otherwise drawn uniformly between 10 and 20 ms for each trial.
Weights are bounded in $[0,\wmax]$, and $k=\theta/\wmax$ is the number of maximal inputs that must coincide
to fire the neuron; we use $k=10$ unless stated. The neuron also receives a balanced background, private to
it and unrelated to the pattern: excitatory and inhibitory Poisson inputs of equal rate and weight, with
zero mean and a standard deviation $\sigma$ of the membrane potential of $0.05\,\theta$, a small version of
the synaptic background that cortical neurons receive in vivo \citep{Destexhe2003}. This background is
present in every simulation except the reproduction of \citet{Masquelier2008}, and in
Section~\ref{sec:margin} its amplitude is the variable.

Plasticity is additive, nearest-spike STDP with hard bounds \citep{KistlerVanHemmen2000,Song2000,Morrison2008}. At every output spike each
synapse changes by $W(\Delta t)+\wout$, where $\Delta t$ is the lag of the afferent's last arrival and
$\wout<0$ is a fixed depression of all synapses at every output spike, which stabilises the output rate
\citep{Kempter1999,Kempter2001}. The pre-before-post
window $W$ is either the plain exponential $A_+e^{-\Delta t/\tau_+}$ or the three-phase window
\begin{equation}
W(\Delta t) = A_+\left[(1+a)\,e^{-\Delta t/\tau_+} - a\,e^{-\Delta t/\tau_d}\right],\qquad
a = \left[e^{\Delta_0(1/\tau_+-1/\tau_d)}-1\right]^{-1},
\label{eq:window}
\end{equation}
which keeps the peak $A_+$ at $\Delta t\to0$, crosses zero at $\Delta_0$ and is negative beyond it
($\tau_+=8$ ms, $\tau_d=20$ ms, $\Delta_0$ between 5 and 10 ms). The shape follows the triphasic rule that
\citet{Waddington2012} used for synfire chains and the slice measurements of \citet{Nishiyama2000} and
\citet{WittenbergWang2006}, where potentiation turns into depression beyond 15 to 25 ms, and a calcium-based
model of NMDA-dependent plasticity predicts such a second depression at long positive lags
\citep{Shouval2002}. The classical rule
also has a post-before-pre lobe: every arrival is depressed by $A_-e^{-\Delta t/\tau_-}$, with $\Delta t$
the time since the last output spike, $\tau_-=20$ ms and $A_-\tau_-=A_+\tau_+$. We use the classical rule,
plain window with this lobe, for the single detector of Sections~\ref{sec:window} and~\ref{sec:conditions},
and the three-phase window without the lobe from Section~\ref{sec:drift} on; Section~\ref{sec:margin}
compares the two. Throughout, $A_+=\wmax/60$ and $\wout=-A_+/10$ unless stated.

A hit is an output spike inside a presentation and a false alarm one outside every presentation. A neuron
is locked when its hit rate is at least 0.7 and its false alarms at most 3 Hz; its latency is the time of
its first spike after the onset; a reproducible spike time is a time after onset at which it fires within
1 ms on at least 70\% of presentations; its winners are the synapses above $\wmax/2$.

\begin{figure}[tbp]
\centering
\includegraphics[width=\linewidth]{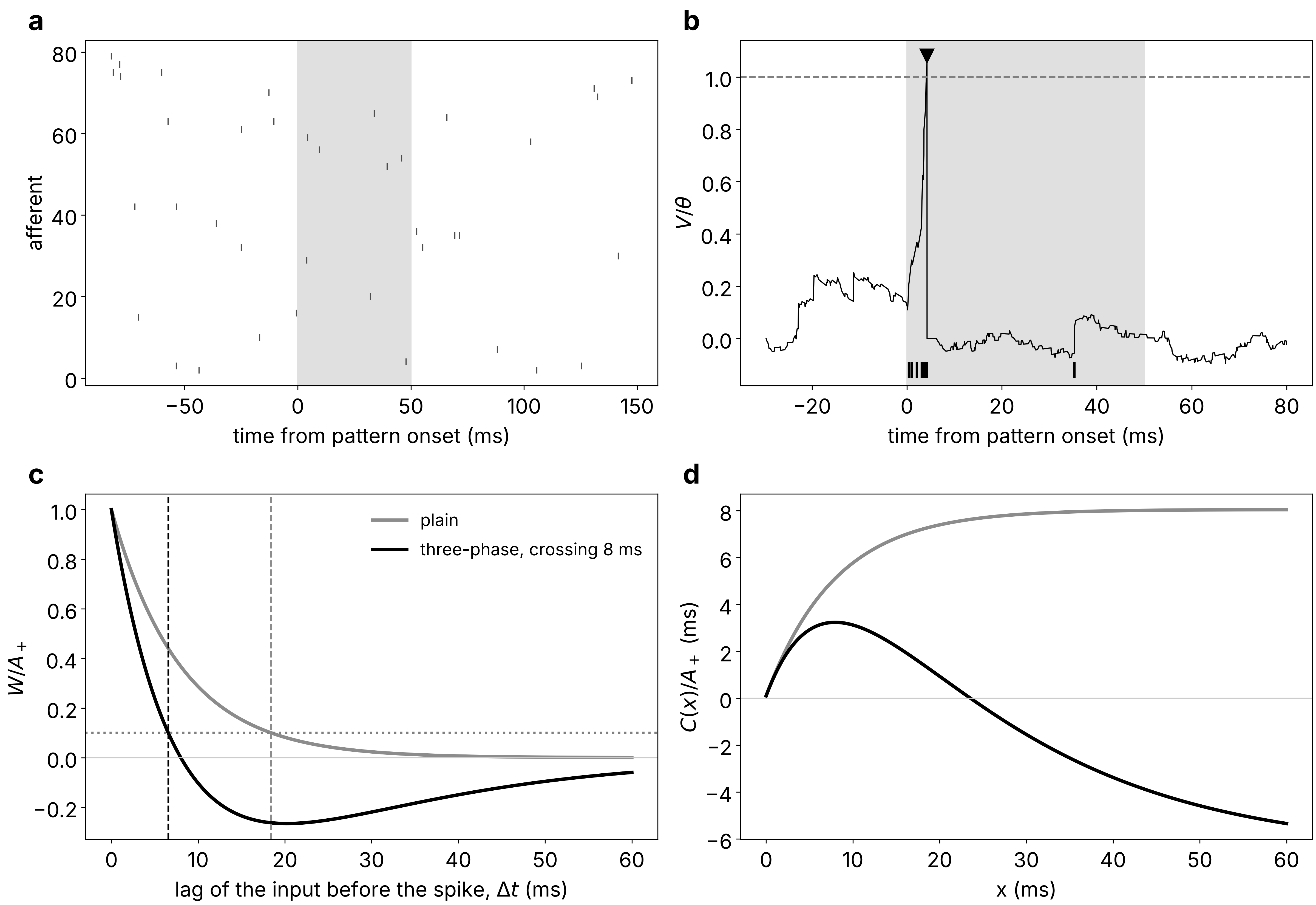}
\caption{\textbf{The setting and the quantities of the theory.} (a) Poisson afferents at 2 Hz around one
presentation of a 50 ms frozen pattern (shaded); inside the presentation the afferents' spikes are the
pattern's, outside they are fresh noise, and the rate is the same in both. (b) Potential of the trained
detector of Fig.~\ref{fig:single} around one presentation: it integrates the first $\tstar$ of the
pattern through its winner inputs (ticks) and fires once threshold is reached (triangle); the irregular
trace outside the pattern is the balanced background. (c) The two pre-before-post windows of
Eq.~\eqref{eq:window}, the plain exponential and the three-phase window crossing zero at 8 ms, with the
fixed depression $|\wout|=A_+/10$ (dotted); an input is potentiated only where $W$ lies above that line,
up to the growth zone $G$ (dashed). (d) The running integral $C(x)$ of each window,
Eq.~\eqref{eq:runint}: the net change of an input followed by dense firing for $x$ ms, positive throughout
for the plain window and negative beyond 23 ms for the three-phase window.}
\label{fig:model}
\end{figure}

Figure~\ref{fig:model} shows the setting and the quantities the theory uses.

\subsection{The window and latency a detector converges to}
\label{sec:window}

We first reproduced \citet{Masquelier2008} in their own setting, without background. With 100 afferents
at 10 Hz and $\wmax=0.3$, a single neuron becomes selective in 15 of 20 seeds within 600 s; its latency
drifts to the start of the pattern and it keeps the four afferents that fire earliest. Without $\wout$, the
plain rule runs away to about 160 Hz in every seed.

\begin{figure}[tbp]
\centering
\includegraphics[width=\linewidth]{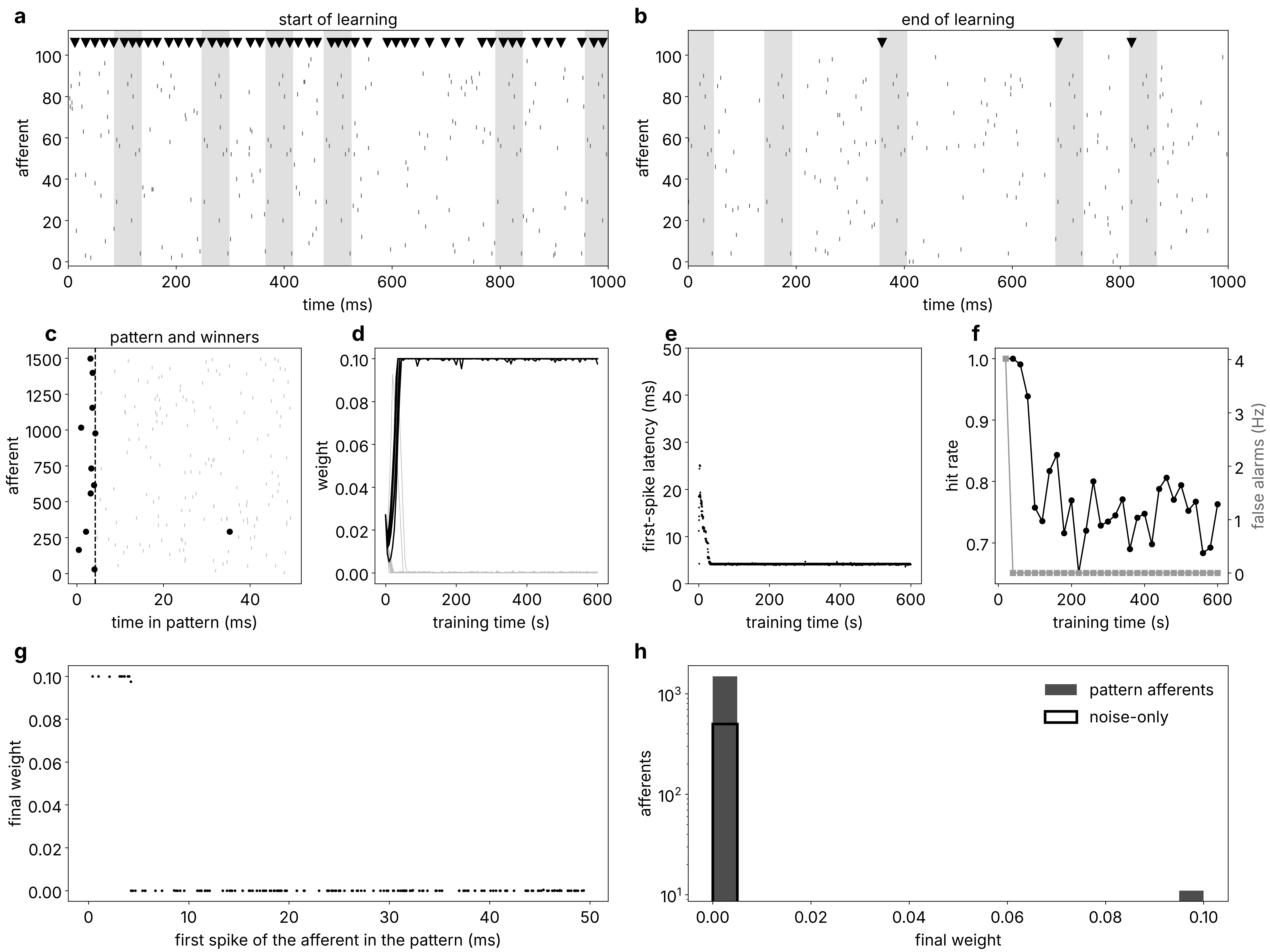}
\caption{\textbf{A single detector needing ten inputs} (1500 pattern and 500 noise-only afferents at 2 Hz,
$\wmax=0.1$, $\tau_m=15$ ms, one 50 ms pattern, classical rule, background $\sigma=0.05\,\theta$, 600 s;
the trial shown is the one whose winner count is closest to $\lambda\tstar$). (a, b) The first 100
afferents and the neuron's spikes (triangles) over one second at the start and at the end of learning;
shaded, presentations of the pattern. (c) The frozen pattern with the spikes of the winning afferents
(dots) and the median latency (dashed). (d) Weights of the winners (black) and of 60 other afferents
(grey) over training. (e) Latency of the first spike on every presentation: it falls to the onset within
30 s. (f) Hit rate and false alarms in 20 s blocks. (g) Final weight against the time of the afferent's
first spike in the pattern: the winners are the afferents firing first. (h) Final weight distribution of
pattern and noise-only afferents; the noise-only afferents are all pruned.}
\label{fig:single}
\end{figure}

A detector needing about ten inputs works with 1500 pattern afferents and 500 noise-only afferents at
2 Hz, $\wmax=0.1$ and a 50 ms pattern (Fig.~\ref{fig:single}). In ten trials, each with its own pattern,
every neuron became a detector: its winners were exactly the 11 or 12 afferents that fire first in the
pattern, every noise-only afferent was pruned to below 3\% of $\wmax$, and it fired at the start of the pattern with a latency jitter of
0.06 to 0.48 ms, median 0.18 ms, and produced no false alarm. A shuffle of the pattern that keeps every
afferent's spike count and redraws the times was never answered. The detectors do miss presentations:
the median trial responds to 76\% of them, the range is 57 to 97\%, and 8 of the 10 pass the locking
criterion. The background of $0.05\,\theta$ is enough for this because the pruned detector has almost no
margin above threshold, as Section~\ref{sec:margin} derives.

After learning, the winners fire in a stretch just before the neuron's spike. If they fire at a density
$\lambda$, in spikes per millisecond summed over afferents, and the neuron starts from rest, its potential
grows as $V(t)=\wmax\lambda\tau_m(1-e^{-t/\tau_m})$ and reaches threshold at
\begin{equation}
\tstar = \tau_m \ln\frac{\rho}{\rho-1},\qquad \rho = \frac{\wmax\lambda\tau_m}{\theta}=\frac{\lambda\tau_m}{k}.
\label{eq:tstar}
\end{equation}
Three statements follow. The stretch of pattern the detector integrates is $\tstar$. The latency it
converges to is also $\tstar$, because latency reduction pushes the window to the earliest point at which
the pattern can just reach threshold. And the number of winners is about $\lambda\tstar$, with
$\tstar\approx k/\lambda$ when $\rho$ is large: a detector needing $k$ coincident inputs waits until $k$
winners have arrived. The 11 or 12 winners above compare with $\lambda\tstar$ between 11.1 and 11.6 for the
ten patterns.

\begin{figure}[tbp]
\centering
\includegraphics[width=0.95\linewidth]{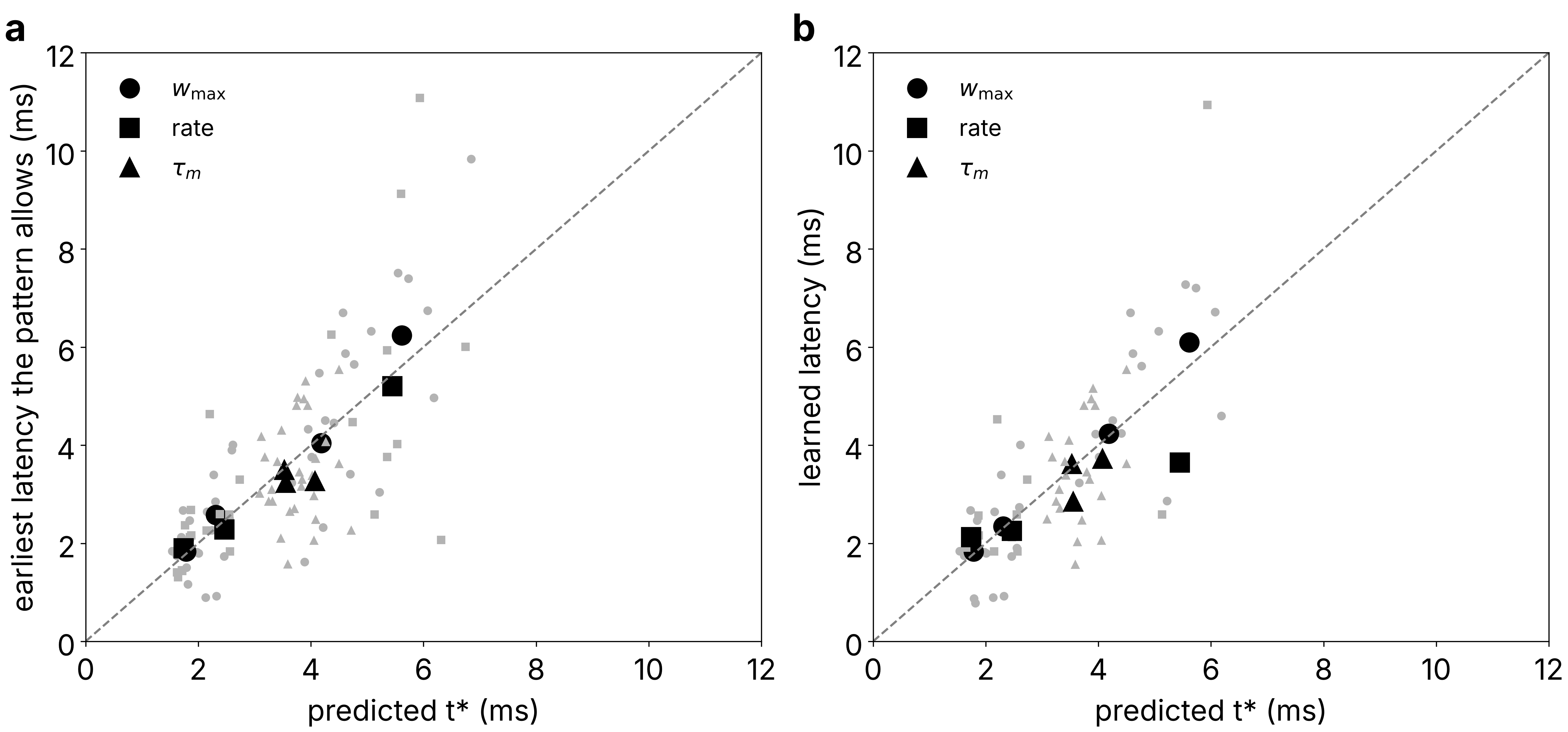}
\caption{\textbf{The closed-form window.} (a) Predicted $\tstar$, Eq.~\eqref{eq:tstar}, against the
earliest latency the frozen pattern allows, the first time at which the pattern's own spikes, all at
$\wmax$, bring a neuron from rest to threshold, for sweeps of $\wmax$ (circles), rate (squares) and
$\tau_m$ (triangles) around the setting of Fig.~\ref{fig:single}; small grey symbols, single trials with
their own pattern; large black symbols, the median over ten trials. (b) Predicted $\tstar$ against the
latency learned by the locked trials. Dashed, identity.}
\label{fig:theory}
\end{figure}

We tested Eq.~\eqref{eq:tstar} on sweeps of $\wmax$, of the afferent rate and of $\tau_m$ around this
setting, ten points with ten trials each, every trial with its own pattern (Fig.~\ref{fig:theory}).
Against the earliest latency the frozen pattern allows, the median relative error over the points is
8.2\%; against the latency the locked trials learned it is 8.6\%, and the learned latency divided by
$\tstar$ has a median of 1.01 over all 73 locked trials. The winners follow $\lambda\tstar$ across the
sweep, from 6 at $\wmax=0.2$ to 17.5 at $\wmax=0.07$. Applied to the parameters of
\citet{Masquelier2018}, $10^4$ afferents at 3.2 Hz, $\tau=18$ ms and thresholds of 370 and 250 maximal
inputs, Eq.~\eqref{eq:tstar} gives windows of 17.5 and 19.4 ms without jitter. With their $\pm3.2$ ms jitter
the cell reaches threshold only if the window is at least 21 to 22 ms, and the self-consistent window is 21
to 23 ms, inside the 20.7 to 25.3 ms they accepted as optimal; their exhaustive search found 23 ms. Their
theory says which window is optimal; ours says which window STDP converges to; together they give the
optimal threshold without a search, and Eq.~\eqref{eq:tstar} can be inverted to set the threshold for a
desired window.

\subsection{Conditions for a detector that needs many inputs}
\label{sec:conditions}

A detector that fires on three or four coincidences fires on chance coincidences too, so we wanted
$k\approx10$. Two conditions emerged. First, the winners' own background spikes within one integration
window, $k\,r\,\tau_m$, must be well below one, because STDP prunes the detector to the minimal firing
set and leaves less than one spike of margin, as Section~\ref{sec:margin} derives. Second, the pattern must
carry most of the initial drive, so that the first output spikes are locked to it. The density $\lambda$
should therefore be raised through the number of afferents, not their rate. In the reproduction setting,
at equal $Nr=2$ spikes/ms, $N=200$ at 10 Hz gives 16 of 20 selective seeds while $N=100$ at 20 Hz gives 2
of 20; at $Nr=3$ the numbers are 12 of 20 against 0 of 20. This comparison was made in the reproduction
setting, without background.

\subsection{Latency drift: the growth zone, and a window that slows it}
\label{sec:drift}

Latency reduction is the signature of the single detector, and it has a quantitative cause. An input that
arrives $\Delta t$ before the output spike is potentiated only where $W(\Delta t)>|\wout|$; the end of this
growth zone is $G$, the root of $W(G)=|\wout|$. For the plain exponential, $G=\tau_+\ln(A_+/|\wout|)$,
which is 18.4 ms at $\wout=-A_+/10$ and 12.9 ms at $-A_+/5$, in both cases longer than the window $\tstar$
of about 5 ms. Inputs that fire before the current window therefore keep gaining weight, the neuron fires a
little earlier on the next presentation, and the process repeats until the window reaches the onset, where
there are no earlier inputs to recruit. The drift is a property of the rule: it stops only where $G$ no
longer reaches beyond the window.

Earlier work stopped the drift by competition, with one-winner-take-all inhibition making three neurons
stack behind one another \citep{Masquelier2009}. We act on it in the single neuron by changing the shape of
the window. With the three-phase window of Eq.~\eqref{eq:window} the growth zone is set by the crossing:
4.3, 5.8, 6.6 and 7.9 ms for crossings at 5, 7, 8 and 10 ms with $\wout=-A_+/10$. Inputs that fire more
than $G$ before the spike are now depressed, so the window can creep forward only as far as $G$ exceeds
$\tstar$. Our design postulate is that $G$ should be of the order of $\tstar$: long enough to potentiate the
neuron's own window, too short to reach the inputs before it.

\begin{figure}[tbp]
\centering
\includegraphics[width=\linewidth]{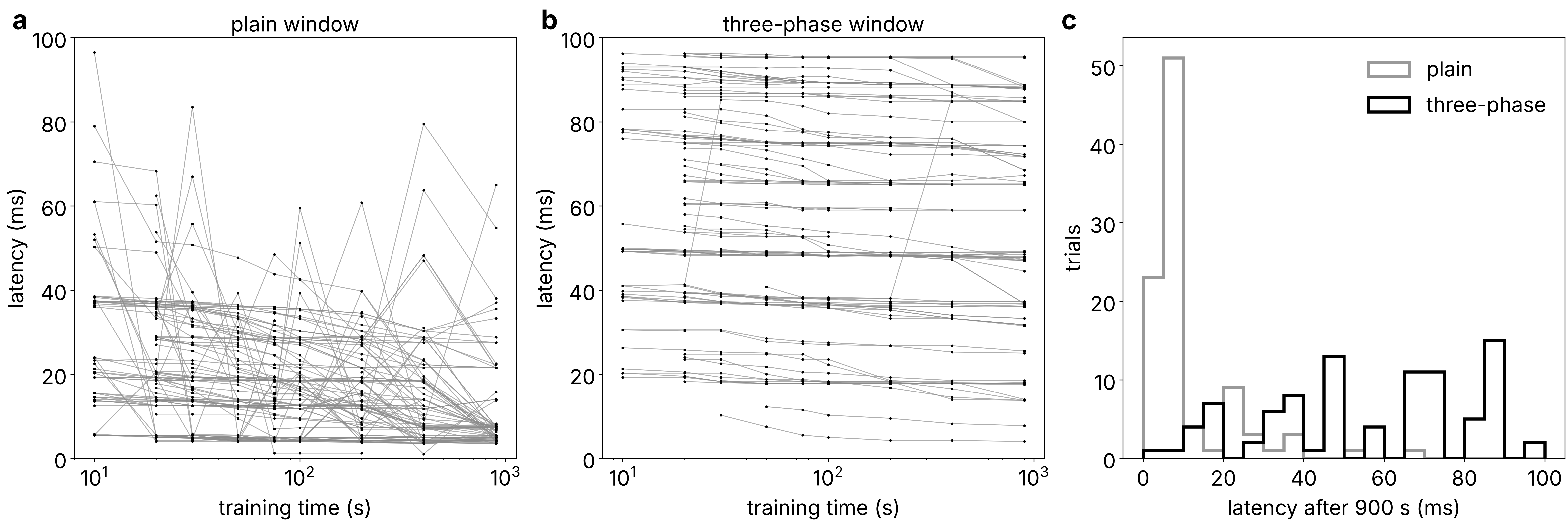}
\caption{\textbf{Latency drift under the two windows} (one 100 ms pattern of 232 spikes over 1000
afferents at 2 Hz, $k=10$, $\wout=-A_+/10$, background $\sigma=0.05\,\theta$, 100 trials on five patterns,
900 s). (a) Plain exponential window: latency of every locked trial at nine checkpoints, each on a fresh
test stream; the trials collapse to the first 25 ms. (b) Three-phase window crossing zero at 8 ms: the
trials stay spread over the pattern. (c) Distribution of latencies after 900 s.}
\label{fig:drift}
\end{figure}

Figure~\ref{fig:drift} tests this on one 100 ms pattern of 232 spikes over 1000 afferents at 2 Hz, with
$k=10$, $\wout=-A_+/10$ and a crossing at 8 ms, in 100 trials, 20 on each of five patterns. The two windows
start alike: at 10 s of training the neurons that already have a reproducible spike time are spread over
the whole pattern under both rules. Under the plain window they then collapse to the onset. At 900 s all
100 neurons are locked, 91\% of them within the first 25 ms, with a median latency of 6.8 ms; they fire
3.8 times per presentation and keep 57 winners, because the 18 ms growth zone has recruited every input of
the first stretch of the pattern. Under the three-phase window the neurons stay where they locked: 91 of
100 are locked at 900 s, with a median latency of 59 ms and an interquartile range of 36 to 74 ms; 14\%
lie within the first 25 ms; each fires once per presentation and keeps 13 winners, close to
$\lambda\tstar=11.8$. A residual creep remains: between 100 and 900 s the latency moves earlier by a median
of 1.25 ms, interquartile range 0.5 to 3.6 ms. Recorded presentation by presentation, the creep is not
continuous: the latency stays on a plateau for tens to hundreds of seconds and then slides earlier in steps
of a fraction of a millisecond, the spacing of the pattern's spikes.

\subsection{The slack $G-\tstar$ sets learning and creep}
\label{sec:slack}

\begin{figure}[tbp]
\centering
\includegraphics[width=0.95\linewidth]{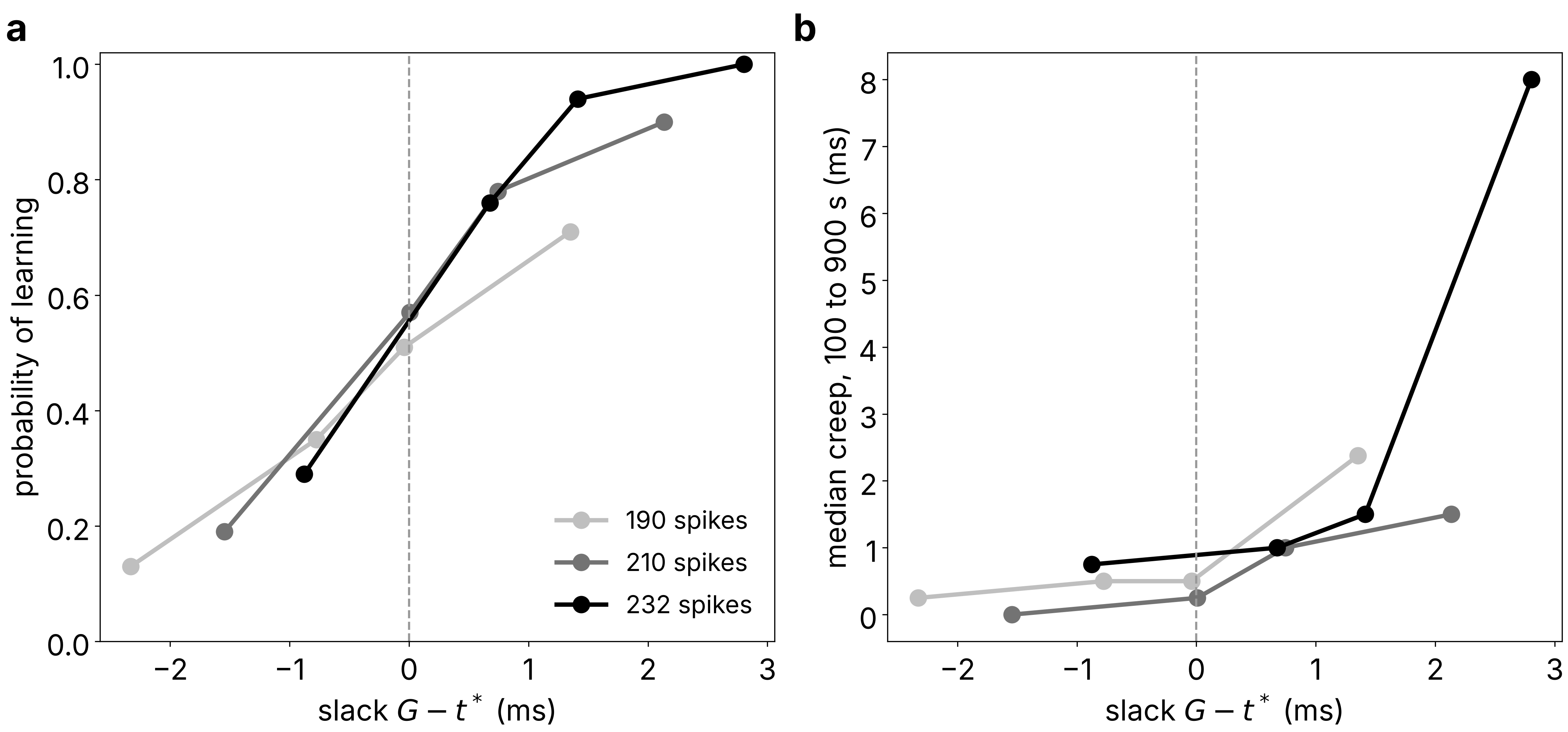}
\caption{\textbf{The slack $G-\tstar$ sets learning and creep} (three-phase window with crossings at 5, 7,
8 and 10 ms, patterns of 190, 210 and 232 spikes per 100 ms over 1000 afferents, $k=10$,
$\wout=-A_+/10$, background $\sigma=0.05\,\theta$, 100 trials per point on five patterns, 900 s).
(a) Fraction of trials locked after 900 s against the mean slack of the condition. (b) Median creep of
the latency between 100 and 900 s.}
\label{fig:slack}
\end{figure}

The postulate $G\approx\tstar$ has two sides, and both can be measured. If $G<\tstar$, the rule cannot
potentiate all the inputs the neuron needs: the earliest of them receive only the fixed depression, and
the window cannot be held. If $G>\tstar$, the rule potentiates inputs before the window, and the latency
creeps. We varied the crossing, and with it $G$, at 5, 7, 8 and 10 ms, and the pattern density, and with
it $\tstar$, at 190, 210 and 232 spikes per 100 ms, which gives $\tstar$ of about 6.5, 5.8 and 5.1 ms at
$\tau_m=15$ ms; 100 trials per condition, 20 on each of five patterns, 900 s (Fig.~\ref{fig:slack}).

The probability that the neuron learns is set by the slack $G-\tstar$, computed with each trial's own
$\tau_m$. It is 0.13 to 0.29 at a slack of $-0.9$ to $-2.3$ ms, 0.51 to 0.57 at zero, 0.76 to 0.78 at
$+0.7$ ms, and 0.90 to 1.00 at $+2.1$ to $+2.8$ ms. Up to $+0.7$ ms the three densities lie on one curve;
at $+1.4$ ms the sparsest pattern learns less often than the densest, 0.71 against 0.94. The creep grows
with the slack as well: its median between 100 and 900 s is at most 1 ms up to a slack of $+0.7$ ms, 1.5 to
2.4 ms at $+1.4$ to $+2.1$ ms, and 8 ms at $+2.8$ ms. The rule cannot have both certain learning and no
drift. A usable band lies at a slack of about $+0.7$ to $+1.4$ ms, where the neuron learns in 71 to 94\% of
trials and its median latency moves by 1 to 2.4 ms in 800 s; the setting of
Fig.~\ref{fig:drift} lies at its upper edge, and there 47\% of locked trials still move by more than 2 ms.
The design rule is therefore to choose the crossing so that $G$ exceeds the $\tstar$ of the patterns to be
learned by about one millisecond. A crossing chosen for one density fails on sparser patterns, as the
earlier observation that only about half of the neurons learned a 190-spike pattern at a crossing of 8 ms
now follows from a slack of zero.

The three-phase window has a second cost, which the same formalism predicts. Under the nearest-spike rule
an afferent that fires at time $u$ in the pattern is paired with every output spike that follows until it
fires again, usually long after the presentation at 2 Hz. If the neuron fires densely, at rate $\nu$ for a
time $x$, the afferent's change is close to $\nu$ times the running integral
\begin{equation}
C(x)=\int_0^x W\,d\Delta t = A_+\left[(1+a)\,\tau_+\left(1-e^{-x/\tau_+}\right)-a\,\tau_d\left(1-e^{-x/\tau_d}\right)\right].
\label{eq:runint}
\end{equation}
For the plain window $C$ is positive and tends to $A_+\tau_+$, so a densely firing neuron favours the
pattern afferents over the others. For the three-phase window $C$ changes sign at 12.1, 19.0, 23.4 and
36.4 ms for crossings at 5, 7, 8 and 10 ms and tends to $-18.4$, $-9.4$, $-6.6$ and $-2.7\,A_+$ms. A neuron
that keeps firing for longer than that after a pattern afferent depresses it faster than the other
afferents, which is anti-selective. The three-phase rule is therefore selective only when the neuron fires
sparsely within a presentation, ideally once, which the fixed depression $\wout$ and a moderate initial
drive ensure. The same negative tail prunes afferents that never take part in a pattern.

\begin{figure}[tbp]
\centering
\includegraphics[width=0.95\linewidth]{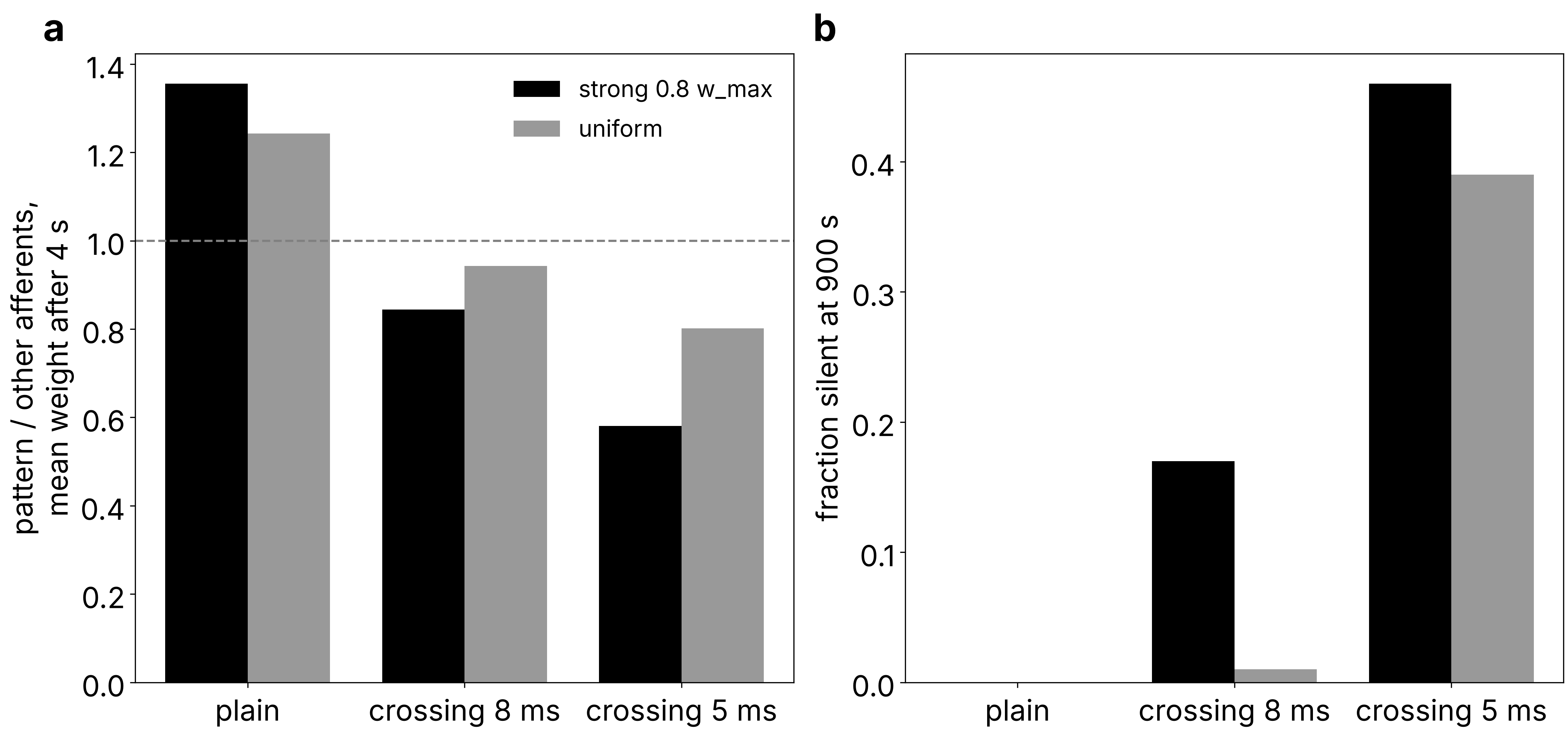}
\caption{\textbf{Dense firing under the three-phase window depresses the pattern's own afferents.} The
drift setting of Fig.~\ref{fig:drift}, started from strong weights $0.8\,\wmax$ (black) or from weights
uniform in $[0,\wmax]$ (grey); plain window, three-phase window crossing at 8 ms and at 5 ms; 100 trials per
condition on five patterns. (a) Mean weight of the afferents that fire in the pattern divided by that of
the other afferents, after 4 s of training; dashed, no preference. (b) Fraction of neurons with no spike
in a 100 s test stream after 900 s.}
\label{fig:runint}
\end{figure}

We tested this by starting the neuron of Fig.~\ref{fig:drift} from strong uniform weights, $0.8\,\wmax$,
which make it fire 5 to 9 times per presentation and 54 to 66 Hz between presentations in the first
seconds, or from weights uniform in $[0,\wmax]$ (Fig.~\ref{fig:runint}; 100 trials per condition on five
patterns). After 4 s of dense firing, the afferents that fire in the pattern have a mean weight of
$0.52\,\wmax$ against $0.38\,\wmax$ for the others under the plain window, $0.31$ against $0.37\,\wmax$ at a
crossing of 8 ms, and $0.21$ against $0.37\,\wmax$ at a crossing of 5 ms: the plain window favours the
pattern's afferents and the three-phase windows depress them, in the order of $C(\infty)$. At 900 s all 100
neurons are locked under the plain window, 60 at a crossing of 8 ms with 17 silent, and none at 5 ms with 46
silent. From uniform initial weights the crossing at 8 ms locks 93 of 100 and only one falls silent, so the
loss of 33 neurons is the cost of the dense initial firing. At a crossing of 5 ms the slack is negative,
which by itself lowers locking (Fig.~\ref{fig:slack}); there the early depression of the pattern's afferents
is the direct evidence.

\subsection{What the rule leaves after the spike: the margin}
\label{sec:margin}

STDP prunes a detector to the minimal set of inputs that reaches threshold, and the margin it leaves can be
derived. Let the neuron's spike time vary across presentations with standard deviation $\sigma_s$. An
input arriving at time $u$ near the spike changes at each output spike by $+A_+$ if the spike comes after
it, by $-A_-$ if it comes before, and by $\wout$ in both cases. It stays at $\wmax$ only if
\begin{equation}
P(\text{spike after } u) > p^{*} = \frac{A_- + |\wout|}{A_+ + A_-}.
\label{eq:pstar}
\end{equation}
Inputs that arrive after the median spike but are kept act as a backup: when the neuron is late, or its
threshold is higher, they still bring it to threshold. They are kept up to $z\sigma_s$ after the median
spike, with $z=\Phi^{-1}(1-p^{*})$, so their number is about $\lambda z\sigma_s$, and their drive relative to
$\theta\approx\lambda\wmax\tstar$ gives the margin
\begin{equation}
\delta \approx z\,\frac{\sigma_s}{\tstar}.
\label{eq:margin}
\end{equation}
With balanced lobes, $A_-\tau_-=A_+\tau_+$, and $\wout=-A_+/10$, $p^{*}=0.4$ and $z=0.25$. Without
post-before-pre depression, $p^{*}=0.1$ and $z=1.28$, five times more. A margin thus needs both the lobe
off and a spread of the spike time. This is the quantitative version of the observation of
\citet{Masquelier2018} that a rule with only a fixed depression per output spike is more robust than one
with timing-dependent depression: the post-before-pre lobe throttles exactly the backup inputs that make up
the margin. We tested the two ingredients separately, with a missing input spike as the probe: on every
presentation of a test stream, with the weights frozen, one input spike chosen at random among the
load-bearing ones, the winner spikes that arrive before the median spike time, is deleted.

\begin{figure}[tbp]
\centering
\includegraphics[width=0.95\linewidth]{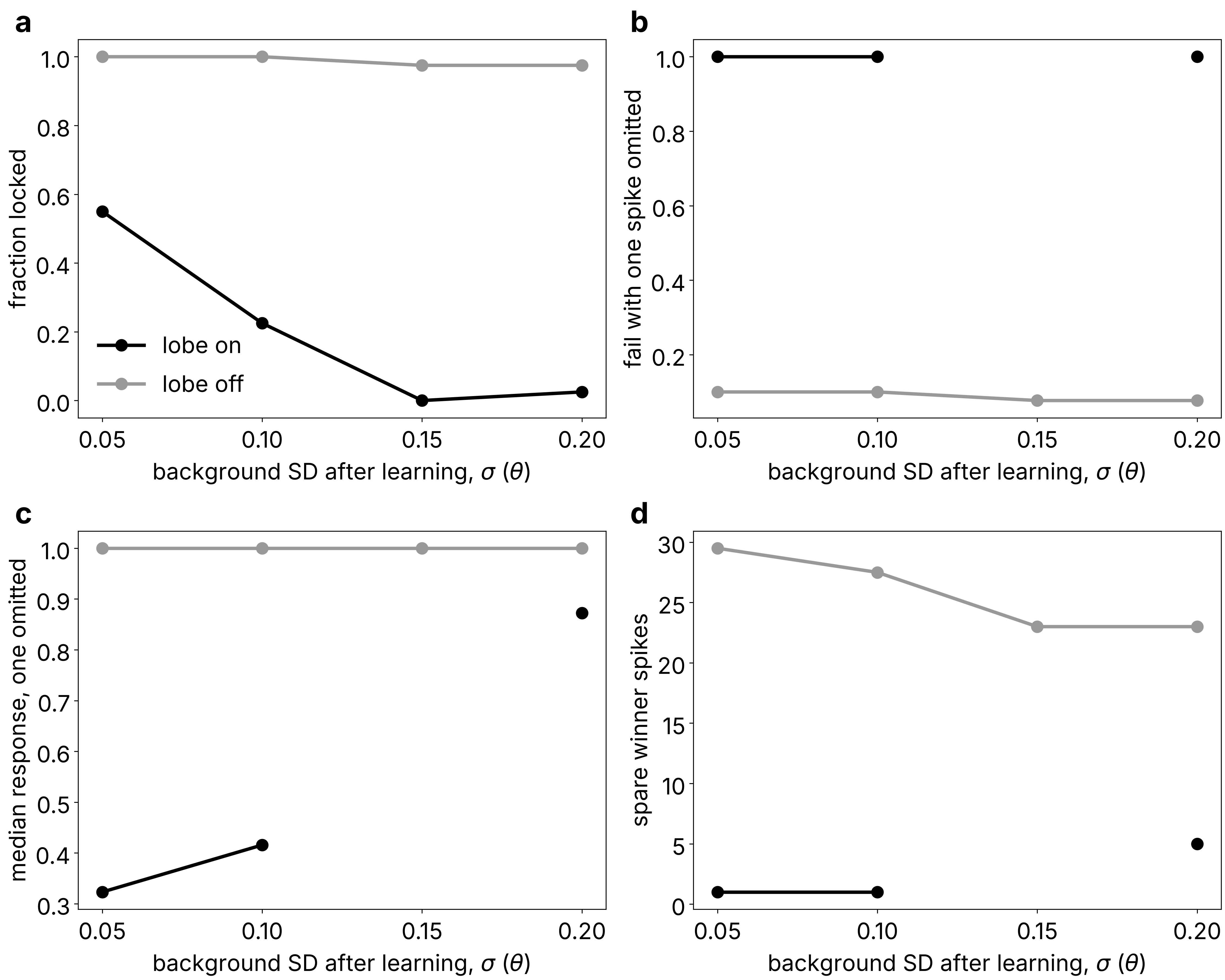}
\caption{\textbf{The classical detector with and without the post-before-pre lobe.} The detector of
Fig.~\ref{fig:single}, 600 s at the baseline background followed by 300 s at the background given on the
axis, tested with that background; 40 trials per point, each with its own pattern. (a) Fraction locked.
(b) Fraction of locked neurons whose response falls below 0.9 when one load-bearing input spike is deleted
from every presentation. (c) Median response with one spike deleted. (d) Spare winner spikes, arriving
within 10 ms after the median spike time.}
\label{fig:rescue}
\end{figure}

\paragraph{The lobe.}
The detector of Fig.~\ref{fig:single} was trained for 600 s with the lobe on or off, then trained for
300 s more with the background raised to 0.1, 0.15 or $0.2\,\theta$ or left at $0.05\,\theta$, and tested
with the background as at the end (Fig.~\ref{fig:rescue}; 40 trials per point, each on its own pattern).
With the lobe on, 21 of 40 neurons were locked after acquisition and 22 after the further 300 s at the
baseline. These fire once per presentation, hold
about 11 load-bearing winners and one spare, respond to 85\% of intact presentations but to 32\% when one
spike is missing and to 4\% when two are, and every one of them fails the omission test. Raising the
background does not rescue them; it removes them: 22, 9, 0 and 1 of 40 are still locked at 0.05, 0.1, 0.15
and $0.2\,\theta$. This is Eq.~\eqref{eq:pstar} at $p^{*}=0.4$: once the spike moves, the trigger inputs land
after it on some presentations and the lobe depresses them, so the minimal set erodes. With the lobe off
the same neuron never reaches a single-spike fixed point. After its first spike at the onset the pattern
keeps driving it; it fires about three times per presentation, every spike's growth zone keeps the inputs
before that spike, and it holds 47 winners, of which 10 are load-bearing and 30 spare. All 40 neurons are
locked, the median response with one or two spikes missing is 1.00, and 36 of 40 respond to more than 90\%
of presentations with one spike missing. The background trims the spare inputs to 23 at $0.15\,\theta$ and
leaves the robustness unchanged; false alarms stay at a median of 0 Hz up to $0.15\,\theta$ and reach
0.03 Hz at $0.2\,\theta$.

\begin{figure}[tbp]
\centering
\includegraphics[width=0.95\linewidth]{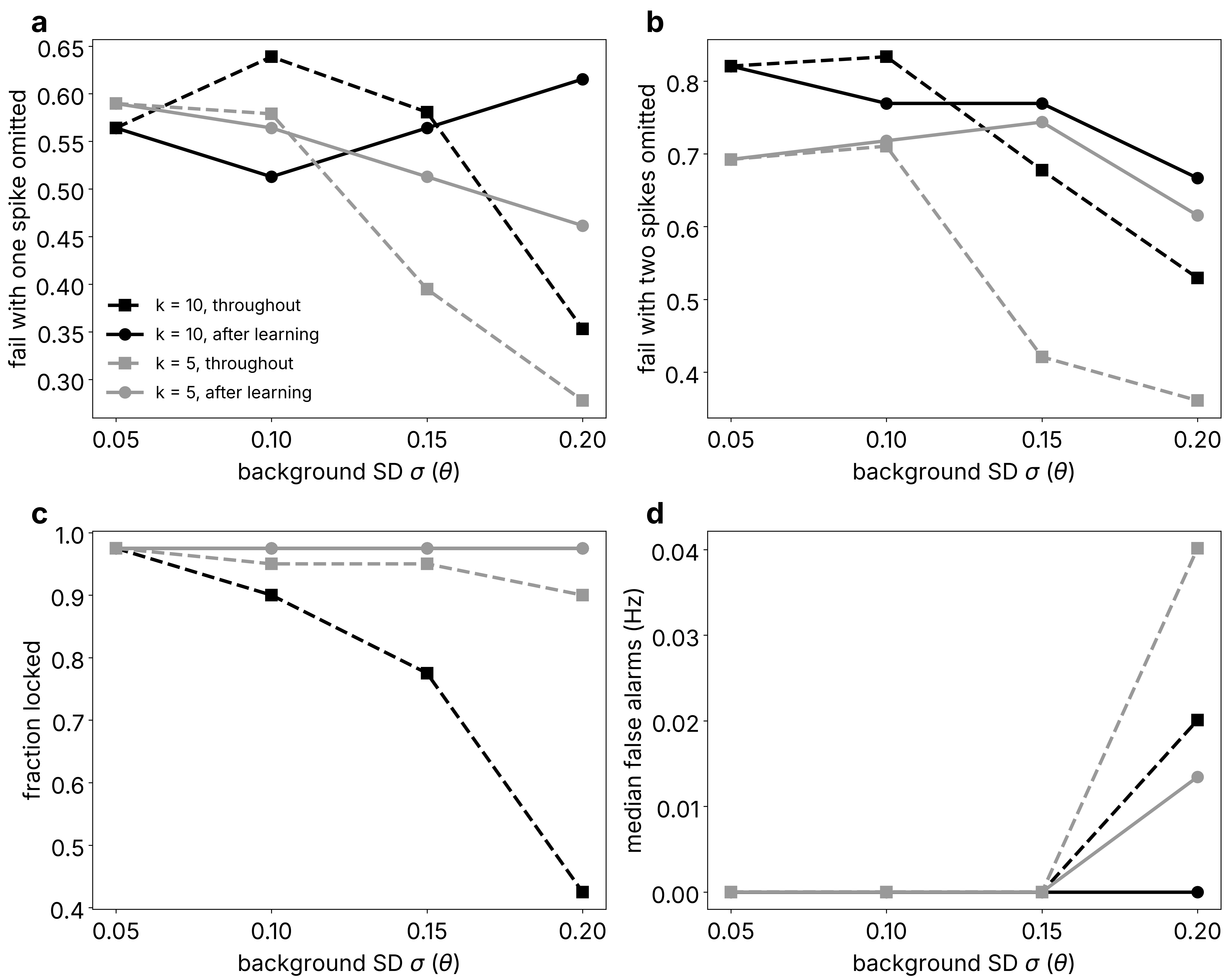}
\caption{\textbf{Background noise and the margin of a single-spike detector.} Three-phase window crossing
8 ms, no lobe, $\wout=-A_+/10$, one 100 ms pattern in noise, 900 s, $k=10$ (black) and $k=5$ (grey), with
the background raised for the whole training (dashed) or after 450 s (solid); 40 trials per point on 20
patterns. (a) Fraction of locked neurons whose response falls below 0.9 with one load-bearing input
spike deleted from every presentation. (b) The same with two deleted. (c) Fraction locked. (d) Median
false-alarm rate in the gaps.}
\label{fig:noise}
\end{figure}

\paragraph{The spread of the spike time.}
A detector that fires once per presentation needs the spread $\sigma_s$ of Eq.~\eqref{eq:margin}. We gave
it that spread with the background, in the drift setting of Fig.~\ref{fig:drift} with the three-phase
window and no lobe, at $k=10$ and at $k=5$, where one input is $0.2\,\theta$ and 500 afferents with
116-spike patterns keep $\tstar$ the same. The background was raised either for the whole 900 s or only
after the first 450 s (Fig.~\ref{fig:noise}; 40 trials per point, two on each of 20 patterns). At the
baseline nearly every neuron locks, 39 of 40 at both $k$, but the single-spike detector is fragile: 56\%
of the $k=10$ neurons and 59\% of the $k=5$ neurons respond to fewer than 90\% of presentations with one
spike missing, and their median response with two missing is 0.33 and 0.02. Raising the background after
learning does what Eq.~\eqref{eq:margin} says, but not enough. At $k=10$ the spread of the spike time rises
from 0.25 to 1.0 ms and the spare winner spikes from 2 to 4, against $\lambda z\sigma_s$ of 0.7 to 3.0; the
median response with two spikes missing rises from 0.33 to 0.77; but the fraction that fails with one
missing stays between 0.51 and 0.62, and the intact response itself falls from 1.00 to 0.92. At $k=5$ the
failing fraction falls from 0.59 to 0.46. Raising the background during learning helps more at $k=5$, from
0.59 to 0.28, because the neurons then fire 1.6 to 1.8 times per presentation and keep 8 to 9 spare spikes;
it costs false alarms, a median of 0.04 Hz and at most 0.26 Hz at $0.2\,\theta$, and at $k=10$ it prevents
learning, with 39, 36, 31 and 17 of 40 locked across the sweep.

Both tests point the same way. Eq.~\eqref{eq:margin} correctly predicts what limits the margin and which
way it moves: post-before-pre depression removes it, and the spread of the spike time adds spare inputs in
the predicted number. But a few spare inputs scattered after the spike are a weak margin for a neuron that
fires once, because they often arrive too late, when the earlier inputs have decayed. The detectors that
tolerate a missing spike are the ones that fire more than once per presentation, whose later spikes keep
the inputs before them as spares: the classical detector without the lobe, and the $k=5$ detector trained
with background noise.

\subsection{A short potentiating lobe after the spike supplies the margin}
\label{sec:lobe}

\begin{figure}[tbp]
\centering
\includegraphics[width=\linewidth]{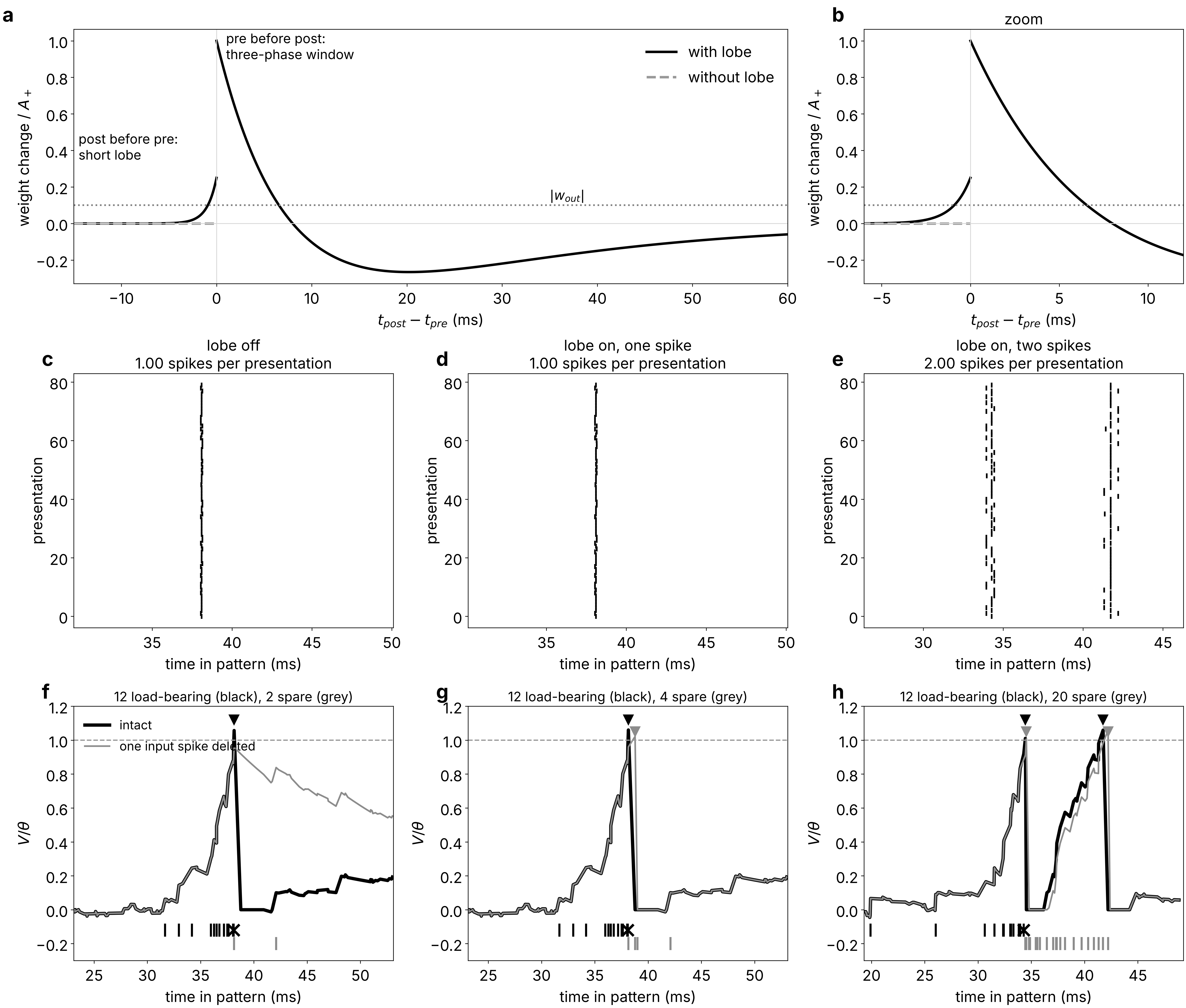}
\caption{\textbf{The short post-before-pre potentiating lobe.} (a) The full STDP window used, weight
change per pairing in units of $A_+$ against $t_{post}-t_{pre}$: the three-phase window crossing at 8 ms for
pre before post, and for post before pre either nothing (dashed) or the lobe $A_+/4\,e^{-d/1\,\mathrm{ms}}$;
dotted, the fixed depression $|\wout|$ paid at every output spike. (b) Zoom. (c to e) Output spike times
over 80 presentations of three trained neurons: without the lobe (c), the same trial with the lobe (d),
and a trial with the lobe that fires twice (e). (f to h) Membrane potential of the same three neurons in
one presentation, intact (black) and with one load-bearing input spike deleted (grey), with the same
background in both; ticks, arrivals of load-bearing (black) and spare (grey) winner spikes; cross, the
deleted spike.}
\label{fig:lobe}
\end{figure}

The analysis names what is missing. A contact that arrives just after the output spike receives the fixed
depression at that spike and no potentiation, so it decays, and the neuron is left with exactly the inputs
that fire it. A rule that potentiates such contacts keeps them. We added to the post-before-pre side a
short potentiating lobe: every arrival $d$ milliseconds after the last output spike gains
$A_{pp}e^{-d/\tau_s}$ (Fig.~\ref{fig:lobe}a,b). Against the fixed depression $|\wout|$ paid at every spike,
a contact is kept if it arrives within
\begin{equation}
d^{*}=\tau_s\ln\frac{A_{pp}}{|\wout|}
\label{eq:lobe}
\end{equation}
after the spike, so the lobe adds about $\lambda d^{*}$ spares, and their drive relative to
$\theta\approx\lambda\wmax\tstar$ gives a margin of about $d^{*}/\tstar$, with no dependence on $\sigma_s$.
The lobe cannot move the spike earlier, because inputs that arrive after the spike never cause it, so it
should not add drift. Two risks have to be checked: the spares arrive just after the reset and could fire
a second spike, and a rule that potentiates more could weaken selectivity.

\begin{figure}[tbp]
\centering
\includegraphics[width=\linewidth]{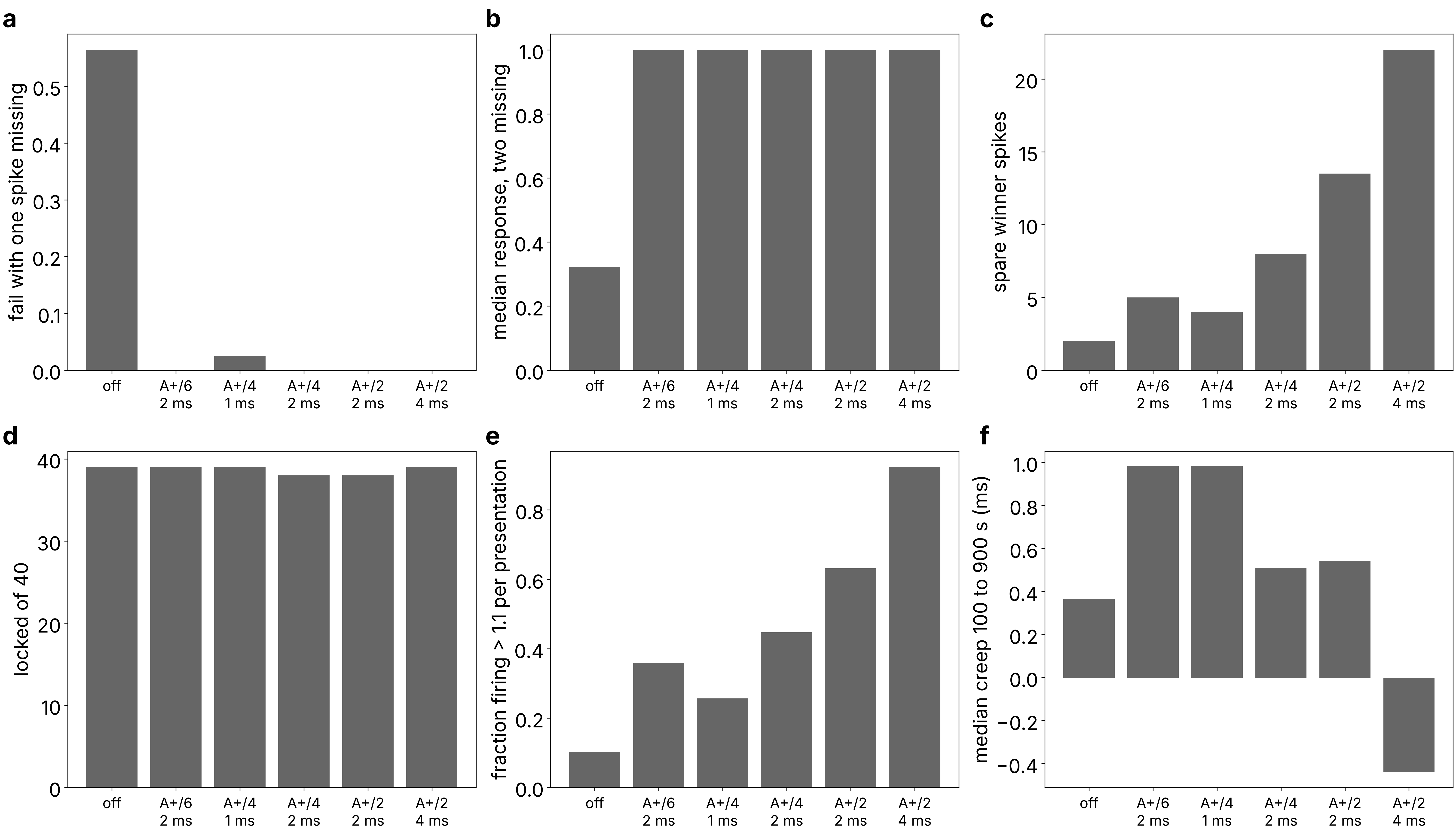}
\caption{\textbf{The lobe gives the margin without other costs except occasional second spikes.} Single-spike
detector of Fig.~\ref{fig:noise} at $k=10$ and the baseline background, without the lobe and with five
lobes given as $A_{pp}$ and $\tau_s$; 40 trials per setting on 20 patterns. (a) Fraction of locked neurons
whose response falls below 0.9 with one load-bearing input spike deleted from every presentation.
(b) Median response with two deleted. (c) Spare winner spikes, arriving within 10 ms after the median spike
time. (d) Neurons locked. (e) Fraction of locked neurons firing more than 1.1 spikes per presentation.
(f) Median creep of the latency between 100 and 900 s.}
\label{fig:lobeval}
\end{figure}

We tested five lobes, $A_{pp}$ from $A_+/6$ to $A_+/2$ and $\tau_s$ from 1 to 4 ms, on the single-spike
detector of Fig.~\ref{fig:noise} at the baseline background, $k=10$, 40 trials per setting with each trial
paired to a trial without the lobe on the same pattern and seed (Fig.~\ref{fig:lobeval}). Without the lobe,
56\% of locked neurons fail with one input spike missing, the median response with two missing is 0.32,
and with 1 ms of jitter it is 0.91. With every lobe, 0 to 3\% fail with one spike missing, the median
response with two missing is 1.00, and with jitter it is 1.00. Nothing else gets worse: 38 or 39 of 40
neurons lock in every setting, false alarms stay at a median of 0 Hz and at most 0.05 Hz, the spike time
keeps its spread of about 0.2 ms, and the median creep between 100 and 900 s is between $-0.4$ and 1.0 ms,
against 0.4 ms without the lobe. The spares follow Eq.~\eqref{eq:lobe}: at the weakest lobes, $A_+/4$ with
$\tau_s=1$ ms and $A_+/6$ with 2 ms, $d^{*}$ is 0.9 and 1.0 ms and $\lambda d^{*}$ is 2.1 and 2.4, and the
neurons hold 4 and 5 spares against 2 without the lobe.

The cost is the second risk named above. The fraction of locked neurons that fire more than once per
presentation is 10\% without the lobe, 26\% with $A_+/4$ and 1 ms, 36\% with $A_+/6$ and 2 ms, and rises to
92\% with $A_+/2$ and 4 ms. The second spike is as reliable as the first and stays inside the pattern
(Fig.~\ref{fig:lobe}e). The margin does not come from it: neurons that still fire once tolerate a missing
spike as well, with 0 to 3\% failing under every lobe against 63\% of single-spike neurons without it.
Figure~\ref{fig:lobe}f,g shows the mechanism in one neuron. Without the lobe it holds two spares; deleting
one of its load-bearing input spikes leaves its potential at $0.95\,\theta$ and it stays silent. With the
lobe the same neuron, on the same pattern and with the same background, holds four spares in the millisecond
after its spike and still fires, 0.6 ms later.

Two further checks used the weakest lobe, $A_{pp}=A_+/4$ with $\tau_s=1$ ms. Over the slack band of
Fig.~\ref{fig:slack}, the probability of learning changes by between $-0.02$ and $+0.08$ at the twelve
combinations of crossing and density, higher in ten of them, and the median creep changes by at most
0.25 ms except at the largest slacks, where it is smaller: 1.25 against 2.4 ms at $+1.4$ ms on the sparsest
pattern and 4.3 against 8 ms at $+2.8$ ms. On the multi-pattern stream of
Section~\ref{sec:floor}, adoption is unchanged, 0.50, 0.21 and 0.18 for the three most frequent patterns at
$-A_+/10$ against 0.46, 0.19 and 0.17, and no neuron with $\wout<0$ fires a single spike in 300 s of
pattern-free input. The lobe therefore gives the single-spike detector the margin that the analysis of
Section~\ref{sec:margin} found missing, without changing what it learns, where it locks or what it
ignores.

\subsection{One neuron facing many patterns: the share rule and the frequency floor}
\label{sec:floor}

When several patterns recur, which of them can a neuron keep? The rule as written gives a necessary
condition. A contact gains about $A_+$ each time the neuron fires on pattern $p$ within $G$ after the
contact's arrival, and loses $|\wout|$ each time the neuron fires on anything else, because its last arrival
then lies far outside the window. Averaged over the neuron's spikes, the contact survives only if the
spikes on $p$ exceed a share
\begin{equation}
s^{*}=\frac{|\wout|}{A_+}
\label{eq:floor}
\end{equation}
of all of them. Before a neuron is selective, its share of spikes on $p$ is roughly $p$'s share of the
stream, so a pattern well below $s^{*}$ is unlikely to be the first thing the neuron locks to, and once the
neuron is locked to another pattern, $p$'s share of its spikes is zero and $p$'s contacts decay.

The same rule excludes $\wout=0$ before any run. With no fixed depression the floor is zero: a neuron
keeps every pattern it ever fires on, and after locking to all $P$ of them it holds about $P\lambda\tstar$
winners, about 190 for 16 patterns of density 2.2 spikes per ms and $\tstar\approx5.4$ ms. With that many
maximal contacts on afferents at 2.2 Hz, the mean drive is about $0.6\,\theta$ with fluctuations of about
$0.2\,\theta$, whatever the stream contains: an integrator sitting a few standard deviations below
threshold, not a detector. A fixed depression per output spike, or something that does its work, is
therefore a requirement of the multi-pattern problem; we keep the $\wout=0$ run only as the control that
tests this prediction (Section~\ref{sec:control}).

\begin{figure}[tbp]
\centering
\includegraphics[width=\linewidth]{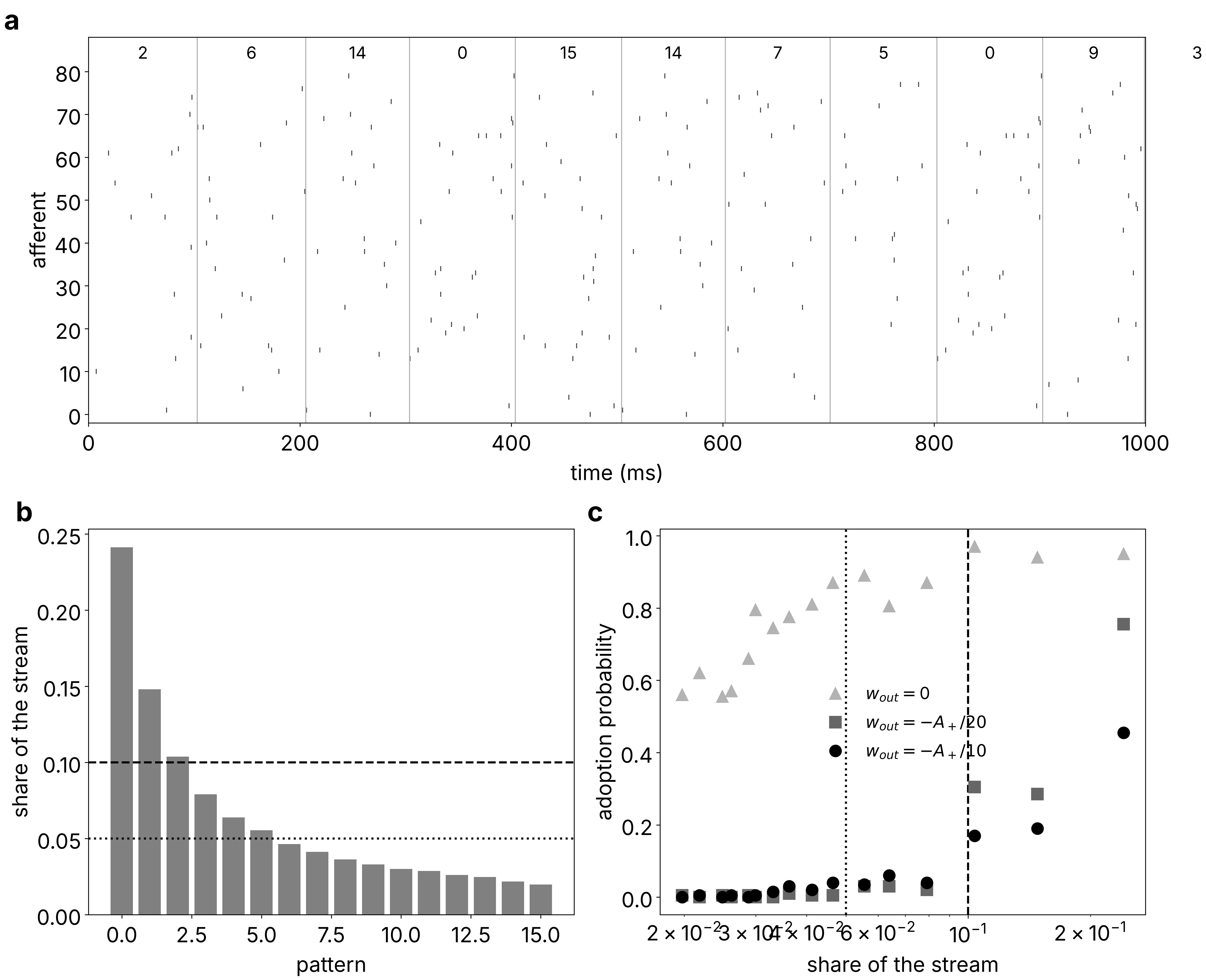}
\caption{\textbf{The stream and which patterns a neuron adopts.} (a) One second of the training stream for
the first 80 of the 1000 afferents; the patterns, numbered by frequency, follow each other without gaps.
(b) Share of the stream per pattern; dashed and dotted lines, the floors $|\wout|/A_+$ for
$\wout=-A_+/10$ and $-A_+/20$. (c) Probability that a neuron holds a reproducible spike time in a pattern
against the pattern's share, 200 trials per $\wout$, 3600 s; lines as in (b).}
\label{fig:floor}
\end{figure}

We presented 16 frozen patterns of 95 to 105 ms back to back, with no noise between them, in random order
with Zipf probabilities (Fig.~\ref{fig:floor}a,b): the most frequent pattern takes 24\% of the stream, the
rarest 2\%. All patterns have the same density, 2.2 spikes per ms, so that frequency is their only
difference; with Poisson spike counts, density changes $\tstar$ and through the slack decides whether a
pattern can be learned at all. Two hundred trials per value of $\wout$, 3600 s of training, and a test
stream in which all patterns are equally frequent, so that each is measured on equal terms.

Figure~\ref{fig:floor}c shows the probability that a neuron adopts each pattern, that is, holds a
reproducible spike time in it. At $\wout=-A_+/10$ it is 0.46, 0.19 and 0.17 for the three most frequent
patterns, with shares 0.24, 0.15 and 0.10, and 0.00 to 0.06 for every pattern below share 0.1; 184 of the
200 neurons respond to one pattern only, with a median of 13 winners. At $-A_+/20$ the three most frequent
patterns are adopted with probability 0.76, 0.28 and 0.30 and the rest with at most 0.03; 113 neurons
respond to one pattern only, and the others mostly to two. At $\wout=0$ every pattern is adopted with
probability 0.56 to 0.97, and the median neuron responds to 13 of the 16. The allocation at 300 s is
nearly the same as at 3600 s for both nonzero values, so the rare patterns are excluded, not slow.

Two parts of this agree with Eq.~\eqref{eq:floor} and one does not. The fixed depression makes neurons
selective and the zero depression does not, as predicted. The floor is not a hard boundary: at
$-A_+/10$ a few neurons adopt patterns below share 0.1, and the readout of Fig.~\ref{fig:control}a is one
of them, locked to a pattern with share 0.064. That is consistent with the rule, which concerns the
neuron's own spikes: a neuron that happens to lock first to a rare pattern fires only on it, so that
pattern takes all of its spikes. And the boundary does not move with $\wout$ as predicted. At $-A_+/20$ the
floor of Eq.~\eqref{eq:floor} is at 0.05, yet patterns with shares 0.064 and 0.056 are adopted with
probability 0.03, no more often than at $-A_+/10$; under both values adoption falls between shares 0.10
and 0.08. Halving $\wout$ instead raises the probability of holding the most frequent pattern from 0.46 to 0.76 and
lets neurons hold two patterns: 82 of the 200 hold two and 5 hold three. Which patterns a neuron adopts is decided during acquisition, when a contact is
potentiated only if the neuron happens to fire within $G$ after it, which is much rarer than firing on the
pattern at all, so the effective floor during acquisition lies above $s^{*}$ and depends on how fast the
first pattern captures the neuron. Eq.~\eqref{eq:floor} remains the condition for keeping a pattern once
learned.

\subsection{How many equally frequent patterns one neuron can hold}
\label{sec:capacity}

The share rule also sets how many patterns a neuron can hold when all of them are equally frequent. A
neuron that fires about once on each of the $D$ patterns it detects gives each of them a share $1/D$ of its
spikes. A winner of one of them, arriving a lag $\Delta t$ before the spike, gains $W(\Delta t)$ at the spikes
on its own pattern and loses $|\wout|$ at every spike, so it survives only if $W(\Delta t)>D|\wout|$. The
earliest winners arrive about $\tstar$ before the spike, which gives a capacity
\begin{equation}
D_{\max}\approx\frac{W(\tstar)}{|\wout|},
\label{eq:capacity}
\end{equation}
independent of the number $P$ of patterns presented. With the window crossing at 8 ms and $\tstar\approx5$ ms,
$W(\tstar)\approx0.24\,A_+$, so $D_{\max}$ is 2.4, 4.8, 9.6 and 19 at $\wout=-A_+/10$, $-A_+/20$, $-A_+/40$
and $-A_+/80$.

\begin{figure}[tbp]
\centering
\includegraphics[width=\linewidth]{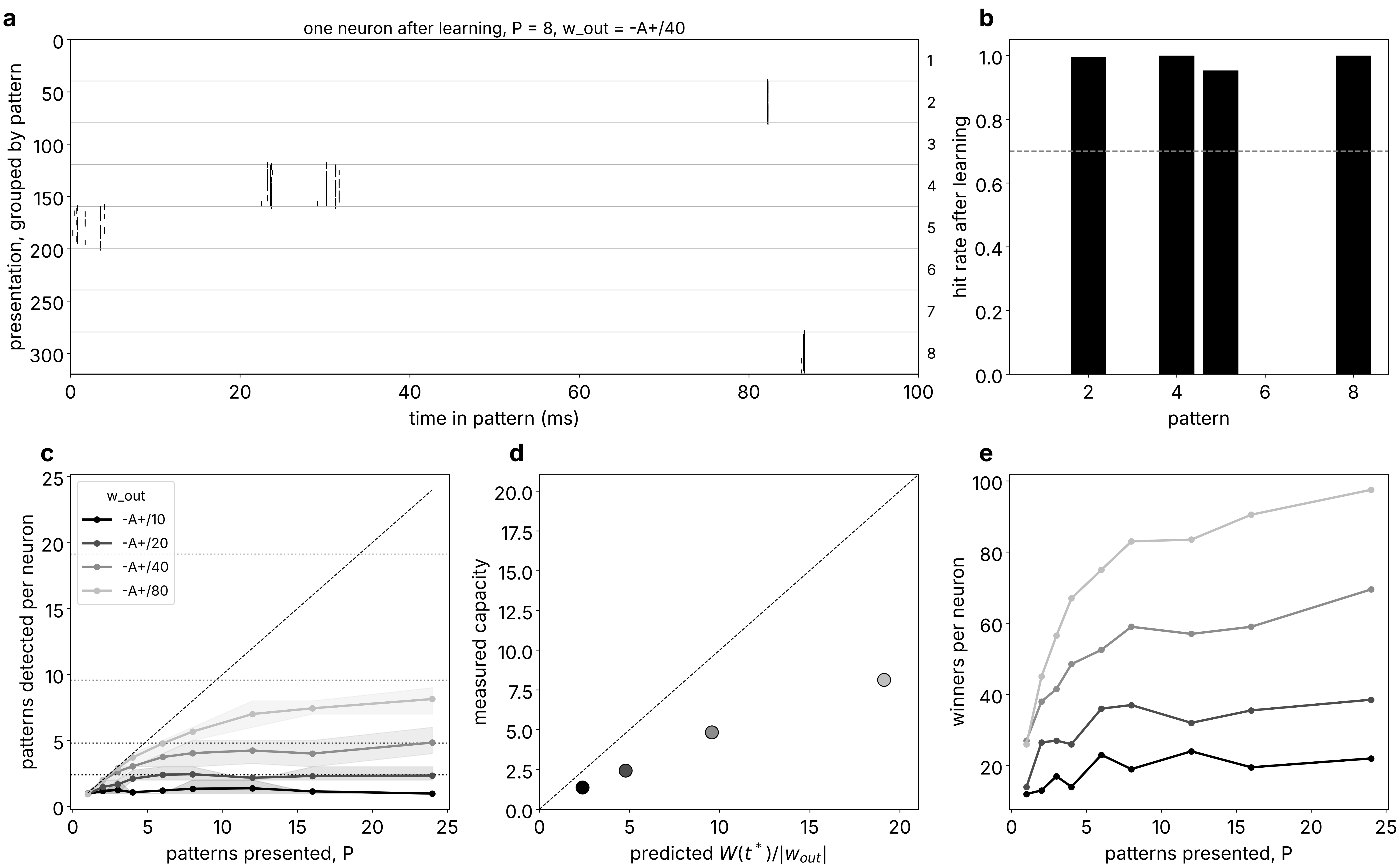}
\caption{\textbf{How many equally frequent patterns one neuron detects.} $P$ patterns of 100 ms with 232
spikes over 1000 afferents at 2 Hz, presented one at a time in Poisson noise covering 25\% of the time,
each presentation drawn uniformly; the neuron of Fig.~\ref{fig:drift} with $k=10$ and the window crossing at
8 ms; 3600 s of training; 30 neurons per point on six pattern sets. (a) Spike times of one neuron after
learning, $P=8$ and $\wout=-A_+/40$, on 40 test presentations of each pattern, grouped by pattern: it
responds to patterns 2, 4, 5 and 8, each at its own time, and never to the others. (b) Its hit rate per
pattern; dashed, the detection criterion 0.7. (c) Patterns detected per neuron against $P$ for four values of
$\wout$, mean and interquartile range; dashed, all patterns detected; dotted, the capacity predicted by
Eq.~\eqref{eq:capacity}. (d) The largest mean number detected against the prediction; the two lightest points
are lower bounds, still rising at $P=24$; dashed, identity. (e) Winners per neuron, median.}
\label{fig:capacity}
\end{figure}

We tested this in the setting of \citet{MasquelierKheradpisheh2018}: patterns of 100 ms shown one at a time
in Poisson noise and covering 25\% of the time, each presentation drawn uniformly from $P$ patterns, with
$P$ from 1 to 24. The neuron is the drift neuron of Fig.~\ref{fig:drift}, with nothing re-tuned: 1000
afferents at 2 Hz, patterns of 232 spikes, $k=10$, crossing at 8 ms, 3600 s of training; 30 neurons per
point, five on each of six pattern sets (Fig.~\ref{fig:capacity}). A pattern counts as detected if the
neuron responds to at least 70\% of its presentations.

Figure~\ref{fig:capacity}a,b shows one neuron trained on eight patterns at $\wout=-A_+/40$. It detects four of
them, on 95 to 100\% of their presentations, each at its own reproducible time, and stays silent on the
other four. Over all neurons the number of patterns detected rises with $P$ and then levels off, as
Eq.~\eqref{eq:capacity} says it should (Fig.~\ref{fig:capacity}c). The plateau is 1.4, 2.4, 4.8 and 8.1
patterns at the four values of $\wout$; the last two are still rising slowly at $P=24$, so they are lower
bounds. Below the plateau a neuron detects every pattern it is shown: at $-A_+/80$, all of them in 100\%
of neurons for $P=2$, 90\% for $P=3$ and 70\% for $P=4$. Above it, each neuron keeps a subset and ignores
the rest, rather than losing all of them. The capacity scales as $1/|\wout|$ as predicted, but at about half
the predicted value, $D_{\max}\approx0.12\,A_+/|\wout|$ (Fig.~\ref{fig:capacity}d). The estimate counts each
winner with its own pattern only; in neurons holding several patterns some load-bearing inputs are winners of
another pattern as well, which this accounting does not capture, and we have not resolved the factor of two.
Selectivity is kept throughout: false alarms in the noise have a median of 0 Hz in every condition and reach
0.006 Hz only at $-A_+/80$ with $P=24$, where the neuron holds 98 winners. The numbers at 1800 s are within
0.2 patterns of those at 3600 s, so the plateaus are not a matter of training time.

\subsection{The control without fixed depression}
\label{sec:control}

\begin{figure}[tbp]
\centering
\includegraphics[width=\linewidth]{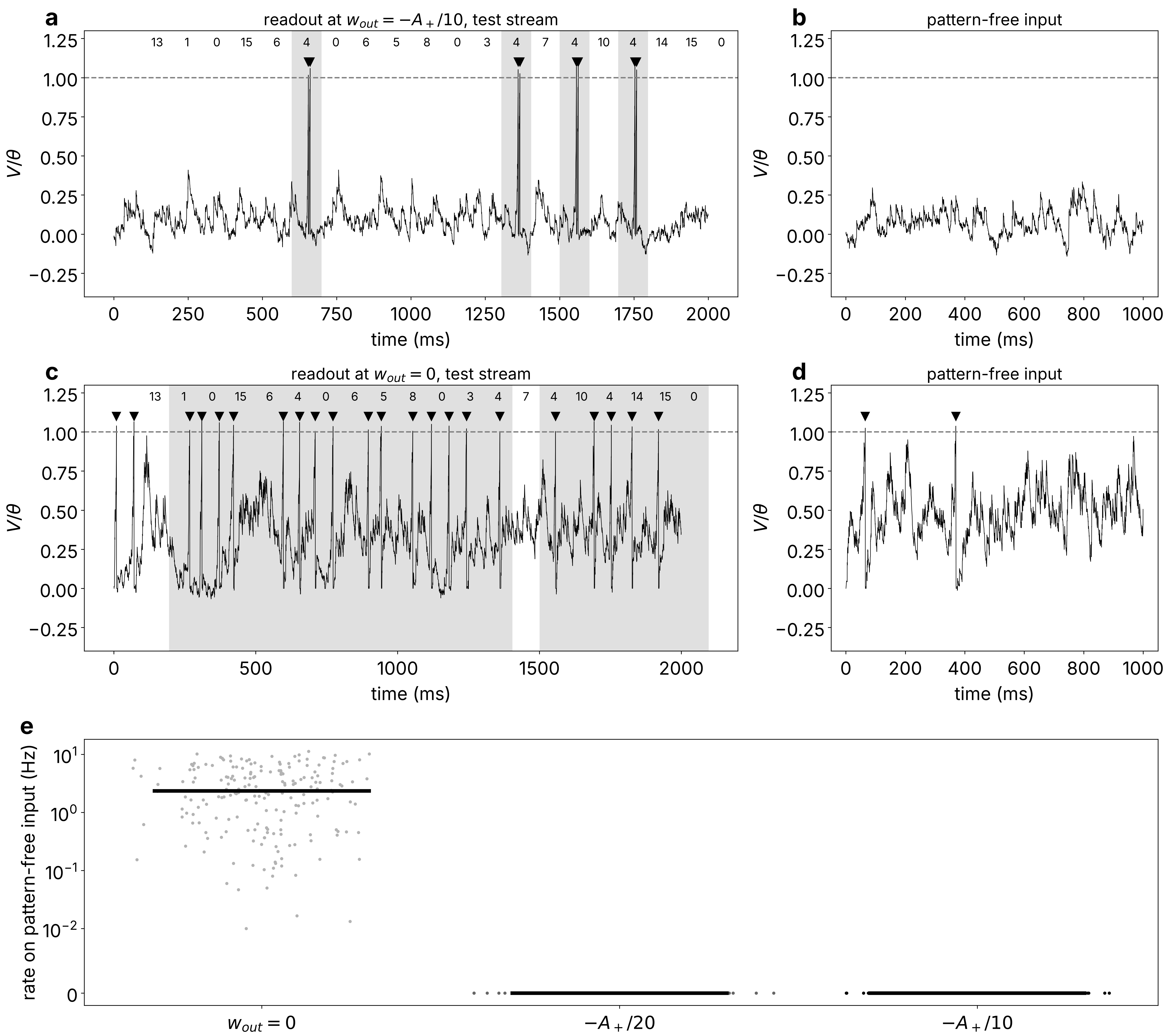}
\caption{\textbf{Fixed depression is what keeps the neuron silent on unseen input.} Membrane potential of
a neuron trained at $\wout=-A_+/10$ that adopted pattern 4 (a, b) and of a neuron trained at $\wout=0$
(c, d), on 2 s of the uniform test stream (a, c; numbers, the pattern presented; shaded, patterns in which
the neuron holds a reproducible spike time) and on 1 s of pattern-free Poisson input at the stream's mean
rate (b, d). Triangles mark the neuron's spikes. (e) Firing rate on 300 s of pattern-free input for all
200 trials per $\wout$; bars, medians.}
\label{fig:control}
\end{figure}

The $\wout=0$ run confirms the prediction. The median neuron keeps 160 of its 1000 contacts strong,
against the $P\lambda\tstar\approx190$ predicted, and on the test stream it fires at 10 Hz, with its
potential hovering around half of threshold (Fig.~\ref{fig:control}c). On the training
stream it looks selective, because it holds reproducible spike times in most patterns. It is not. We ran
the trained neurons, weights frozen, on 300 s of Poisson activity of the same afferents at the stream's
mean rate with no pattern, input they had never seen (Fig.~\ref{fig:control}b,d,e). At $\wout=0$ the median
neuron fires at 2.4 Hz, up to 11 Hz, and 96\% of them above 0.1 Hz; at $-A_+/20$ and $-A_+/10$ not one of
the 400 neurons fired a single spike in 300 s.

The share rule also governs which transitions between patterns a neuron learns. A neuron whose window lies
within $G$ of a pattern's onset has the preceding pattern's tail in its growth zone, and the tail's
contacts survive only if that predecessor comes often enough. Predecessor-dependent early responses,
spike times in the first 20 ms of a pattern that are reproducible after one particular predecessor but
not over all of them, number 745 over the 200 neurons at $\wout=0$, 23 at $-A_+/20$ and none at
$-A_+/10$. A positive $|\wout|$ thus makes the neuron blind to the transition statistics of the stream,
which a later stage can then learn from the order of the responses; with $\wout=0$ the neuron learns
transitions indiscriminately.

\section{Discussion}

\paragraph{What the closed forms add to the simulations.}
\citet{Masquelier2008} showed that STDP finds the start of a repeating pattern, \citet{Masquelier2018} that
the optimal detector integrates a short window and that STDP can reach it, and
\citet{MasquelierKheradpisheh2018} that one neuron can hold several patterns. Each of these was found by
simulation and tuned by search. Equation~\eqref{eq:tstar} says where learning ends and recovers the window
that the exhaustive search found; the growth zone says why the latency drifts and the slack $G-\tstar$
says how far a three-phase window slows it and at what cost to learning; Eq.~\eqref{eq:margin} says why the
detector is fragile and why timing-dependent depression makes it more so; and Eq.~\eqref{eq:floor} says why
a neuron needs a fixed depression to hold patterns selectively. The parameters that were tuned, the
threshold, the window shape, the depression per spike, become design parameters with predictable
consequences.

\paragraph{The plasticity profile and its experimental basis.}
The profile used from Section~\ref{sec:drift} on is not the textbook window, and it is worth stating why it
is a reasonable assumption about real synapses. The textbook window, potentiation when the presynaptic spike
leads and depression when it lags \citep{Markram1997,BiPoo1998}, is one of several shapes measured
\citep{AbbottNelson2000,CaporaleDan2008,Feldman2012}. In the electrosensory lobe of electric fish the window
is reversed, anti-Hebbian \citep{Bell1997}, and corticostriatal synapses show an anti-Hebbian window as well
\citep{Fino2005}. Spiny stellate cells in layer 4 of barrel cortex show depression for both orders
\citep{Egger1999}, and CA3 recurrent synapses potentiation for both orders \citep{Mishra2016}. At one and the
same synapse, CA3 to CA1, the measured curve is potentiation only, bidirectional or depression only depending
on the firing pattern and number of pairings \citep{WittenbergWang2006}. Along the dendrite of a cortical
pyramidal cell both the magnitude and the timing window change with distance from the soma
\citep{Froemke2005,Letzkus2006,Froemke2010}. The window is therefore a property of the synapse and its
context, not a constant, and the question for a model is which shape suits the computation.

Our theory answers that question for a pattern detector, feature by feature, and each feature has a
measured counterpart. The first feature, the depressing tail of the pre-before-post lobe, is seen in hippocampal slices,
where potentiation turns into depression beyond 15 to 25 ms \citep{Nishiyama2000,WittenbergWang2006}, and is
predicted by calcium-based models of NMDA-receptor-dependent plasticity \citep{Shouval2002};
\citet{Waddington2012} used it to stop synfire chains from growing links that skip a layer, and shifting or
reshaping the window is known to change the stability of the learned weights \citep{BabadiAbbott2010}. As far
as we found, the shape had not been used against the latency drift of a single pattern detector; earlier
work stopped the drift with competition \citep{Masquelier2009}. The design rule is the same in both uses:
the crossing must lie beyond the structure to be learned and before the structure to be left alone, one
transmission delay for a chain and the window $\tstar$ for a detector. Our measurements make the rule
quantitative and show that it is a trade-off: the neuron learns reliably only if $G$ exceeds $\tstar$, and the
excess drives a slow creep, about a millisecond per 800 s at a slack of one millisecond. The absence of
post-before-pre depression, the second feature, corresponds to the potentiation-only curves measured at
CA3--CA1 synapses \citep{WittenbergWang2006} and to the potentiation-only rule with a fixed depression per
spike that \citet{Masquelier2018} found more robust; Eq.~\eqref{eq:margin} says why. The third feature,
potentiation for post-before-pre pairings, is measured at CA3 recurrent synapses \citep{Mishra2016} and at
corticostriatal synapses \citep{Fino2005}, and is discussed below. The profile also makes a prediction. With
the crossings measured in slices, 15 to 25 ms, the growth zone at $\wout=-A_+/10$ is 11 to 15 ms, so a
detector with such synapses would read stretches of a pattern of that length, and no shorter: the lag at
which a synapse's potentiation turns into depression sets the temporal resolution of the patterns its
neuron can learn.

\paragraph{Capacity, compared with an optimised neuron.}
\citet{MasquelierKheradpisheh2018} trained one neuron on up to 40 patterns of 100 ms, presented every
400 ms, the same duty cycle as ours, and found it learned 39.5 of 40 on average. Their neuron differs from
ours in what was tuned: for every number of patterns the membrane time constant was set to its theoretical
optimum and the baseline threshold was found by a grid search, the threshold adapted after each spike, it had $10^4$
afferents and needed of order a hundred coincident inputs, and its potentiation was multiplicative. Ours has
one fixed rule and needs ten inputs. Its capacity is set by a single ratio, $|\wout|/A_+$, through
Eq.~\eqref{eq:capacity}, and the measured law, $D_{\max}\approx0.12\,A_+/|\wout|$, says that 40 patterns would
need $|\wout|$ near $A_+/330$, which we have not tested. Two differences in behaviour are worth noting. Beyond
its capacity our neuron does not fail on all patterns but keeps a subset, which a population can then divide
among its members; and its selectivity survives the lowering of $\wout$, with no false alarms up to 98
winners, although at $\wout=0$ it is lost (Section~\ref{sec:control}).

\paragraph{Relation to winner-take-all accounts of pattern selection.}
In winner-take-all circuits with STDP, the allocation of neurons to patterns follows the pattern
frequencies because the circuit implements expectation maximisation \citep{Nessler2013,Kappel2014}, and
plasticity rules can be derived that maximise the information a neuron transmits \citep{Toyoizumi2005}. In a
single neuron without any circuit, frequent patterns are adopted far more often than rare ones, and the
fixed depression sets whether the neuron can hold one pattern, two, or all of them. Rare patterns, which a
winner-take-all circuit still represents in proportion, are seldom adopted by a single neuron with
$\wout>0$.

\paragraph{Giving the detector a margin.}
The fragility of Section~\ref{sec:margin} has a cause the rule names: a contact arriving just after the
spike receives the fixed depression at that spike and no potentiation, so it is lost, and a detector at a
fixed point is left with exactly the inputs that fire it. Our tests separate what helps from what does not.
Removing post-before-pre depression is necessary. A spread of the spike time, supplied by background noise,
adds spare inputs in the number Eq.~\eqref{eq:margin} predicts, but for a neuron that fires once per
presentation these few late inputs are a weak margin. What gives robustness is a neuron that fires more
than once per presentation: its later spikes keep the inputs before them, so the inputs that arrive just
after its first spike become load-bearing for the second and are kept. A short potentiating lobe on the
post-before-pre side does the same at the level of the rule (Section~\ref{sec:lobe}). About a millisecond
wide and a quarter of the peak potentiation, it lets the neuron tolerate one and two missing input spikes
and 1 ms of jitter, with no change in learning, drift, false alarms or the patterns adopted; its only cost
is an occasional second spike, which grows with the lobe's width and amplitude. Potentiation for
post-before-pre pairings is documented at CA3 recurrent synapses, where the window is symmetric and the
mechanism is the after-depolarisation spreading into the dendrite \citep{Mishra2016}. Their window is broad,
and our results say why a narrow one is enough and a broad one is costly: the lobe has to cover only the
spread of arrivals just after the spike, $d^{*}=\tau_s\ln(A_{pp}/|\wout|)$, and a wider lobe keeps inputs that
fire the neuron a second time. The prediction is that synapses onto neurons that read precise spike patterns
should potentiate for inputs arriving within about a millisecond after the postsynaptic spike.

\paragraph{Limitations.}
The potentiating lobe was tested on one neuron type, $k=10$ with the three-phase window crossing at 8 ms,
and with the classical rule it was not tested at all.
Afferents are stationary Poisson processes at one rate; the closed forms assume this and will need checking
on input with rate modulations and correlated afferents, where correlations between inputs, and their
transfer to correlations between outputs, shape what STDP selects \citep{Gutig2003,Bolhasani2013}, and
common inputs that arrive with a time shift can still synchronise their targets \citep{Bolhasani2017}. The rule
is pair based; triplet and voltage-based rules, and the dependence of plasticity on rate and on bursts of
spikes \citep{Sjostrom2001,FroemkeDan2002,PfisterGerstner2006,Clopath2010}, were not considered. Detectors are reliable to about 1 ms of jitter,
whereas \citet{Masquelier2018} worked at $\pm3.2$ ms with hundreds of inputs. Training lasted 900 s for
single patterns and 3600 s for the stream, and the creep was still running at 900 s. The margin tests used
40 trials per point, and the multi-pattern results one set of 16 patterns. Eq.~\eqref{eq:floor} as a
condition for keeping a pattern once learned was not tested directly, for example by training a neuron on
one pattern and then lowering that pattern's share of the stream around $s^{*}$; nor was it tested what
sets the boundary during acquisition, which a finer sweep of $\wout$ and a comparison of $k=5$ with $k=10$
would show. Synapses are delta pulses, and every afferent has a single contact with no delay. Axonal and
dendritic delays change the order in which pre- and postsynaptic spikes reach the synapse, and with it the
structure STDP builds \citep{MadadiAsl2017}, and a time shift between the inputs of two populations
decides whether STDP couples or decouples them \citep{MadadiAsl2023}; STDP in turn selects connections by
their delay \citep{Gerstner1996,Izhikevich2006,Ghadiri2026}. The
reproduction of \citet{Masquelier2008} and the comparison of $N$ against $r$ come from their setting without
background.

\paragraph{Outlook.}
One neuron can read one stretch of one pattern. How a population of such neurons, with no connections
between them, can divide a pattern among its members and compress it into a sparse sequence of events is
the subject of a companion paper. Its sequence of events is the kind of synchronous activity whose
propagation through feedforward and recurrent circuits depends on plasticity, delays and feedback
\citep{BayatiValizadeh2012,Bayati2015,Rezaei2020}, and how much information a population can carry depends on
how its excitatory and inhibitory connections are arranged \citep{Khanjanianpak2025}.

\section{Methods}

\paragraph{Overview.} Every simulation is of one LIF neuron with plastic synapses. To estimate
probabilities we repeat a simulation in independent trials. A trial draws its own initial weights, its own
background noise and, where stated, its own $\tau_m$; trials are grouped on several frozen patterns, so that
the statistics do not belong to one particular pattern. Trials never interact. Each neuron receives every
afferent through one synapse, with no conduction delay.

\paragraph{Input.} Afferents fire as independent Poisson processes at rate $r$, 2 Hz unless stated. A frozen
pattern of length $L$ is drawn once per trial group: either as a Poisson process of the same rate, or, where
its density is controlled, as a given number of spikes placed at uniform times on uniformly chosen
afferents, which is the Poisson process conditioned on its spike count. In single-pattern experiments the
pattern is pasted at onsets separated by $L$ plus a gap of at least $L$ plus an exponential interval, so that
presentations cover 25\% of the time; afferents that take part in the pattern have their background spikes
removed inside presentations, and noise-only afferents, where present, keep firing. In multi-pattern
experiments the patterns follow each other with no gap, each drawn with probability proportional to $1/i$,
$i=1$ to 16, with immediate repeats excluded. Test streams use the same patterns with fresh noise and fresh
onsets; the multi-pattern test stream draws all patterns with equal probability.

\paragraph{Neuron.} The membrane potential decays with time constant $\tau_m$ and jumps by the weight of
every arriving input. When it reaches $\theta=1$ the neuron spikes, the potential is reset to 0 and held there
for 2 ms. The simulation is event driven, with the exact solution of the membrane equation between
arrivals.

\paragraph{Background.} Every neuron receives a private balanced background: excitatory and inhibitory
Poisson inputs at 1 kHz each, with weights $\pm\sigma/\sqrt{\nu\tau_m}$, $\nu=1$ per ms, which gives a
membrane potential of zero mean and standard deviation $\sigma$ in the absence of other input. The
baseline is $\sigma=0.05\,\theta$. These inputs are fixed and not plastic. Without this background the
drift and slack results are the same: in a control run without it, 93 of 100 neurons locked under the
three-phase window, against 91 with it, the probability of learning against slack changed by at most 0.1,
and the creep was slightly smaller, a median of 0.5 ms against 1.25 ms.

\paragraph{Plasticity.} At every output spike at time $t$, every synapse changes by
$W(t-t_i)+\wout$, where $t_i$ is the time of its last arrival; $W$ is the plain or the three-phase window
of Eq.~\eqref{eq:window} with $\tau_+=8$ ms and $\tau_d=20$ ms, $A_+=\wmax/60$. When the post-before-pre
lobe is on, every arrival at time $t$ is also depressed by $A_-e^{-(t-t_{\mathrm{post}})/\tau_-}$, with
$t_{\mathrm{post}}$ the last output spike, $\tau_-=20$ ms and $A_-=A_+\tau_+/\tau_-$. When the short
potentiating lobe is on, every arrival at time $t$ instead gains $A_{pp}e^{-(t-t_{\mathrm{post}})/\tau_s}$,
with $A_{pp}$ and $\tau_s$ as stated; depression lobe and potentiating lobe are never on together. Weights
are clipped to $[0,\wmax]$ after every change.

\paragraph{Measures.} Hit, false alarm, locked, latency, reproducible spike time and winners as defined in
Section~\ref{sec:model}; all are measured on test streams with frozen weights. Reproducible spike times are
found on a 0.25 ms grid as maxima of the fraction of presentations with a spike within $\pm1$ ms, above
0.7, merged when closer than 2 ms. Creep: the latency at 100 s minus the latency at 900 s, for trials
locked at both. Earliest latency a pattern allows: the first time at which the pattern's own spikes, all at
$\wmax$, bring a neuron from rest to threshold. Omission tests: load-bearing winner spikes are the pattern
spikes of winner afferents arriving in the 20 ms up to the neuron's median first-spike time, and spare
ones those arriving in the 10 ms after it; on every presentation of a 200 s test stream one load-bearing
spike chosen at random, or two, is deleted, and the response probability is the fraction of presentations
with at least one spike. Adoption: a reproducible spike time in the pattern on the uniform test stream.
Predecessor-dependent early responses: for a pattern $q$ and predecessor $p$ with at least 15
presentations, a reproducible spike time within the first 20 ms of $q$ after $p$ with no reproducible spike
time within 2 ms of it over all presentations of $q$. Pattern similarity: spikes of two patterns that
match in afferent and within 1 ms, at onset alignment and at the best relative shift in 1 ms steps; two of
our patterns share 1.1 such spikes on average at onset alignment and at most 6 at the best shift, fewer
than the 10 coincident winners a neuron needs.

\paragraph{Experiments.}
\emph{Reproduction} of \citet{Masquelier2008}: 100 afferents at 10 Hz, $\wmax=0.3$, plain window with
$\tau_+=16.8$ ms and $\tau_-=33.7$ ms and balanced lobes, 50 ms pattern, 600 s, no background, 20 seeds.
\emph{Single detector} (Figs.~\ref{fig:model}, \ref{fig:single}): 1500 pattern afferents and 500 noise-only
afferents at 2 Hz, Poisson patterns of 50 ms, $\wmax=0.1$, $\tau_m=15$ ms, initial weights $\wmax/3.7$,
classical rule with the lobe, 600 s, ten trials each with its own pattern, 200 s test streams.
\emph{Sweeps of Eq.~\eqref{eq:tstar}} (Fig.~\ref{fig:theory}): the single-detector setting with
$\wmax\in\{0.07,0.1,0.15,0.2\}$, $r\in\{1.5,2,3,4\}$ Hz and $\tau_m\in\{10,15,20,25\}$ ms varied one at a
time, initial weights $\wmax/3.7$, ten trials per point each with its own pattern.
\emph{Drift} (Fig.~\ref{fig:drift}): 1000 afferents at 2 Hz, patterns of 100 ms with 232 spikes,
$\wmax=0.1$, initial weights uniform in $[0,\wmax]$, $\tau_m$ drawn per trial, plain window or three-phase
window crossing at 8 ms, no lobe, 900 s, 100 trials on five patterns, 100 s test streams at 10, 20, 30, 50,
75, 100, 200, 400 and 900 s. \emph{Slack} (Fig.~\ref{fig:slack}): the drift setting with the three-phase
window crossing at 5, 7, 8 or 10 ms and patterns of 190, 210 or 232 spikes, 100 trials per condition on five
patterns, checkpoints at 50, 100, 300, 600 and 900 s. \emph{Running integral} (Fig.~\ref{fig:runint}): the drift setting with the plain window or the
three-phase window crossing at 8 or 5 ms, initial weights $0.8\,\wmax$ or uniform in $[0,\wmax]$, weights
recorded after 4 s, 100 trials per condition on five patterns, 100 s test stream after 900 s.
\emph{Classical detector and the lobe}
(Fig.~\ref{fig:rescue}): the single-detector setting with the lobe on or off, 600 s at $\sigma=0.05\,\theta$
followed by 300 s at $\sigma\in\{0.05,0.1,0.15,0.2\}\,\theta$, 40 trials per point each with its own
pattern. \emph{Background and margin} (Fig.~\ref{fig:noise}): the drift setting with the three-phase window
crossing at 8 ms, at $k=10$ with 1000 afferents and 232-spike patterns, and at $k=5$ with 500 afferents,
$\wmax=0.2$ and 116-spike patterns; $\sigma\in\{0.05,0.1,0.15,0.2\}\,\theta$ for the whole 900 s or from
450 s on; 40 trials per point, two on each of 20 patterns; 200 s test streams, plus one with 1 ms Gaussian
jitter on every pattern spike. \emph{Potentiating lobe} (Figs.~\ref{fig:lobe}, \ref{fig:lobeval}): the
background-and-margin setting at $k=10$ and $\sigma=0.05\,\theta$, with $(A_{pp},\tau_s)$ in
$\{(A_+/6,2),(A_+/4,1),(A_+/4,2),(A_+/2,2),(A_+/2,4)\}$ ms or no lobe, the same seeds and patterns for every
setting, 40 trials per setting, a 100 s test at 100 s and the omission and jitter tests at 900 s; the slack
sweep and the multi-pattern experiment repeated with $(A_+/4,1\text{ ms})$. Example neurons of
Fig.~\ref{fig:lobe} are re-trained from their seeds; the deletion shown is the first load-bearing spike and
background realisation found that silence the neuron without the lobe. \emph{Multi-pattern}
(Figs.~\ref{fig:floor}, \ref{fig:control}): 1000
afferents, 16 patterns of 95 to 105 ms with 2.2 spikes per ms each, $\wmax=0.1$, three-phase window
crossing at 8 ms, no lobe, $\wout\in\{0,-A_+/20,-A_+/10\}$, initial weights uniform in $[0,\wmax]$, 200
trials per value, 3600 s, uniform test stream of 1200 s (400 s at the 300 s checkpoint), pattern-free test
of 300 s at 2.2 Hz per afferent. \emph{Capacity} (Fig.~\ref{fig:capacity}): 1000 afferents at 2 Hz, $P\in\{1,2,3,4,6,8,12,16,24\}$
patterns of 100 ms with 232 spikes each, presented one at a time at onsets separated by 100 ms plus a gap of
at least 100 ms plus an exponential interval, so that presentations cover 25\% of the time, each presentation
showing a pattern drawn uniformly, background spikes of all afferents removed inside presentations;
$\wmax=0.1$, three-phase window crossing at 8 ms, no lobe, $\wout\in\{-A_+/10,-A_+/20,-A_+/40,-A_+/80\}$,
initial weights uniform in $[0,\wmax]$, $\tau_m$ drawn per neuron; six pattern sets per $P$ and five neurons
per set and $\wout$; 3600 s of training; test streams of 400 s after 1800 s and of 1200 s after 3600 s, with
the same statistics and frozen weights. A pattern is detected if its hit rate is at least 0.7.

\paragraph{Code availability.} All simulations are event driven and exact, written in Python with Numba.
The code is provided as Supplementary Code with this preprint: \texttt{stdp\_core.py} (inputs,
event-driven neuron, plasticity and measures) and the experiment scripts \texttt{single\_detector.py}
(Fig.~\ref{fig:single}), \texttt{tstar\_sweep.py} (Fig.~\ref{fig:theory}), \texttt{drift\_plain.py}
(Fig.~\ref{fig:drift}), \texttt{crossing\_density.py} (Fig.~\ref{fig:slack}), \texttt{running\_integral.py}
(Fig.~\ref{fig:runint}), \texttt{margin.py} (Figs.~\ref{fig:rescue} and~\ref{fig:noise}),
\texttt{post\_pre\_lobe.py} (Figs.~\ref{fig:lobe} and~\ref{fig:lobeval}), \texttt{zipf\_plain.py}
(Figs.~\ref{fig:floor} and~\ref{fig:control}), \texttt{capacity\_uniform.py} (Fig.~\ref{fig:capacity}), with the figure scripts \texttt{paper\_figs\_drift.py} and
\texttt{lobe\_figs.py}. The reproduction of \citet{Masquelier2008} and the comparison of $N$ against $r$
were run with an earlier version of the code.

\paragraph{Competing interests.} The authors declare no competing interests.

\end{document}